\documentclass[10pt,journal,compsoc]{IEEEtran}
\usepackage{amsmath,amssymb,mathtools}

\usepackage{amsthm}
\usepackage{booktabs,graphicx,xcolor,array,tabularx}
\usepackage[shortlabels]{enumitem}
\setlist{leftmargin=*,itemsep=0pt,topsep=2pt,parsep=0pt}
\usepackage[nocompress]{cite}
\usepackage[colorlinks=true,linkcolor=blue!50!black,citecolor=blue!50!black,urlcolor=blue!50!black]{hyperref}
\usepackage[capitalise,noabbrev]{cleveref}
\usepackage{microtype}
\allowdisplaybreaks

\AtBeginDocument{%
 \setlength{\abovedisplayskip}{4pt plus 2pt minus 1pt}\setlength{\belowdisplayskip}{4pt plus 2pt minus 1pt}%
 \setlength{\abovedisplayshortskip}{2pt plus 1pt}\setlength{\belowdisplayshortskip}{3pt plus 1pt minus 1pt}}
\newtheorem{theorem}{Theorem}
\newtheorem{lemma}{Lemma}

\theoremstyle{definition}
\newtheorem{definition}{Definition}

\newcommand{\Fp}{\mathbb{F}_p}
\newcommand{\K}{\mathbb{K}}
\newcommand{\eq}{\mathsf{eq}}
\newcommand{\RS}{\mathsf{RS}}
\newcommand{\Mob}{\mathsf{M}}
\newcommand{\bfs}{\texttt{bf16}}

\newcommand{\vOldProof}{846~MiB}
\newcommand{\vNewProof}{51.6~MiB}
\newcommand{\vOldProofA}{189~MiB}
\newcommand{\vNewProofA}{19.0~MiB}
\newcommand{\vOldVerify}{27.9}
\newcommand{\vNewVerify}{5.7}
\newcommand{\vOldVerifyA}{6.64}
\newcommand{\vNewVerifyA}{0.83}
\newcommand{\vOldProve}{1436}
\newcommand{\vNewProveMin}{53}
\newcommand{\vNewProve}{3204}
\newcommand{\vOldProveA}{488}
\newcommand{\vNewProveA}{1097}
\newcommand{\vOldPeak}{4.6~GiB}
\newcommand{\vNewPeak}{5.1~GiB}
\newcommand{\vOldPeakA}{4.2~GiB}
\newcommand{\vNewPeakA}{4.8~GiB}
\newcommand{\vShrinkA}{10}
\newcommand{\vVerSpeedA}{8.0}
\newcommand{\vOldProveMin}{24}
\newcommand{\vShrink}{16}
\newcommand{\vVerSpeed}{4.9}
\newcommand{\vSlow}{2.2}
\newcommand{\vCommitted}{$4.41\cdot10^{9}$}
\newcommand{\vPhaseRows}{embedding & 5368 & 1149 & 150 & 443 & 126 & 407 & 172\\
block & 61315 & 3046 & 556 & 1643 & 223 & 560 & 620\\
final LN & 7050 & 1419 & 253 & 747 & 152 & 287 & 232\\
vocab.\ chunk & 16914 & 1960 & 321 & 949 & 234 & 559 & 219\\}
\newcommand{\vBlockRows}{556}
\newcommand{\vTamperA}{275}
\newcommand{\vTamperB}{589}
\newcommand{\vCheat}{33}
\newcommand{\vBump}{25}
\newcommand{\vCons}{8}
\newcommand{\vAttacks}{897}
\newcommand{\vAtkStream}{168}
\newcommand{\vAtkRoot}{50}
\newcommand{\vAtkPool}{42}
\newcommand{\vAtkMu}{21}
\newcommand{\vAtkZv}{21}
\newcommand{\vAtkRound}{42}
\newcommand{\vAtkLroot}{21}
\newcommand{\vAtkFin}{21}
\newcommand{\vAtkCol}{63}
\newcommand{\vAtkGpath}{42}
\newcommand{\vAtkLval}{63}
\newcommand{\vAtkLpath}{35}
\newcommand{\vQlin}{82}

\newcommand{\vTimeRows}{embedding & 83.1 & 1.9 & 1.1 & 86.1 & 146.6 & 3.9 & 3.1 & 153.6\\
block & 31.1 & 35.4 & 19.2 & 87.0 & 67.7 & 76.5 & 49.9 & 196.5\\
final LN & 1.0 & 1.9 & 0.6 & 3.6 & 2.8 & 3.9 & 0.9 & 7.7\\
vocab.\ chunk & 6.7 & 22.7 & 12.1 & 43.0 & 19.6 & 45.8 & 30.8 & 97.7\\}
\newcommand{\vClRowsA}{2123}
\newcommand{\vClProofA}{40.5}
\newcommand{\vClVerA}{0.97}
\newcommand{\vClProveA}{923}
\newcommand{\vClPeakA}{4.0}
\newcommand{\vClRowsB}{1080}
\newcommand{\vClProofB}{25.9}
\newcommand{\vClVerB}{0.92}
\newcommand{\vClProveB}{1023}
\newcommand{\vClPeakB}{4.0}
\newcommand{\vClRowsC}{558}
\newcommand{\vClProofC}{19.0}
\newcommand{\vClVerC}{0.83}
\newcommand{\vClProveC}{1097}
\newcommand{\vClPeakC}{4.8}
\newcommand{\vPerBlock}{2.97~MiB}
\newcommand{\vPerBlockProve}{191}
\newcommand{\vPerBlockVer}{0.44}
\newcommand{\vFixedProof}{16.0~MiB}
\newcommand{\vFixedProve}{907}
\newcommand{\vFixedVer}{0.41}
\newcommand{\vExtrapProof}{158~MiB}

\newcommand{\vPcsLo}{18}
\newcommand{\vPcsHi}{27}
\newcommand{\vPcsLigLo}{416~KiB}
\newcommand{\vPcsLigHi}{5.6~MiB}
\newcommand{\vPcsFoldLo}{861~KiB}
\newcommand{\vPcsFoldMid}{1.4~MiB}

\newcommand{\vPcsCross}{22}
\newcommand{\vPcsRatio}{4.0}
\newcommand{\vTradeRows}{rate $1/4$, unique decoding (ours) & 189 & 128 & 64 & 51.6~MiB\\
rate $1/2$, unique decoding & 309 & 128 & 64 & 76.0~MiB\\
rate $1/8$, unique decoding & 155 & 128 & 64 & 44.9~MiB\\
rate $1/4$, 20 bits of grinding$^\ast$ & 160 & 128 & 54--64 & 45.3~MiB\\
rate $1/4$, list decoding & 128 & 112 & 56 & 38.3~MiB\\}
\newcommand{\vTradeGrind}{12}
\newcommand{\vTradeList}{26}
\newcommand{\vTradeEight}{13}

\begin{document}
\title{Succinct Post-Quantum Zero-Knowledge Proofs of Floating-Point Language-Model Inference}
\author{Hassan~Khodaiemehr,~\IEEEmembership{Member,~IEEE,}
Khadijeh~Bagheri,
and~Chen~Feng,~\IEEEmembership{Member,~IEEE}%
\IEEEcompsocitemizethanks{\IEEEcompsocthanksitem H. Khodaiemehr, K. Bagheri, and C. Feng are with the School of Engineering, University of
British Columbia (Okanagan Campus), Kelowna, BC, Canada.\protect\\
E-mail: \{hassan.khodaiemehr, khadijeh.bagheri, chen.feng\}@ubc.ca.}}
\markboth{Preprint}%
{Khodaiemehr \MakeLowercase{\textit{et al.}}: Succinct Post-Quantum Proofs of Floating-Point LLM Inference}

\IEEEtitleabstractindextext{%
\begin{abstract}
Large language models are usually served through interfaces that keep their weights secret, and a user
cannot check that an answer was really computed by the advertised model and not by a cheaper
substitute. The provider can settle this with a zero-knowledge proof: it commits to the weights and
proves that the committed model produced the answer, while the proof reveals nothing else about the
weights. To be useful, the proof should cover the floating-point arithmetic actually used to serve the
model, be small and fast to check, and stay sound against quantum computers. We build such a proof for
\bfs{} inference in which every dot product is computed exactly and rounded once. Its core is a new
hash-based commitment that stores thousands of tables as rows of one Reed--Solomon code and checks all
their claims, and the validity of every row, with a single folding proof. We prove it sound and hiding
and bound the error of every verifier challenge by $2^{-128}$, giving nominal 128-bit classical and 64-bit
quantum security; zero knowledge of the complete proof holds under an explicit masking condition. On two
cores, proving GPT-2 small takes \vNewProveMin{} minutes and \vNewPeak{} of memory; the proof is \vNewProof{}
and is verified in \vNewVerify{} seconds, against \vOldProof{} (\vShrink{} times larger) and \vOldVerify{} seconds
with a standard commitment whose proof grows with the square root of the data. All \vAttacks{} tampering
and cheating attacks we tried were rejected.
\end{abstract}
}
\maketitle
\IEEEdisplaynontitleabstractindextext
\IEEEpeerreviewmaketitle

\section{Introduction}\label{sec:intro}

\IEEEPARstart{A}{} provider that serves a proprietary language model asks its users to trust that
each published output was computed by the model it claims, on the input the user supplied. Users
cannot check this: the weights are a trade secret, the computation is too large to repeat, and the
provider has an incentive to substitute a cheaper or modified model. Zero-knowledge arguments reduce
the need for trust. The provider commits to the parameters and proves that the committed model maps
the input to the output, while the proof reveals nothing else about the
parameters~\cite{zkllm24,zkgpt25,deepprove26}; combined with a commitment published in advance, such a
proof ties every output to one fixed model.

For such a proof to be dependable in deployment, four properties matter beyond soundness and zero
knowledge. The proven relation must be \emph{faithful} to a computation that is actually served,
which for current models is floating-point arithmetic in formats such as \bfs{}; a proof about an
integer approximation of the model leaves a gap that an adversary can use. The proof must be
\emph{succinct}: a client, an auditor or a smart contract should be able to store and check many of
them. Its soundness should offer \emph{long-term security}: proofs about deployed models may be
archived and used in disputes years later, and must not rest on assumptions that a quantum computer breaks, such as the hardness of discrete logarithms behind the
elliptic-curve commitments of most current systems. Finally, the prover should run on
\emph{commodity hardware}, with memory in the gigabytes, although the witness of a complete model has
billions of field elements. No existing system has all four. Systems for language models prove
fixed-point or integer approximations with elliptic-curve
commitments~\cite{zkllm24,zkgpt25,deepprove26,joltatlas26,nanozk26}, and the floating-point arguments
that we are aware of either prove one operation at a time~\cite{garg22,ernstberger24,zip25} or have
proofs whose size grows with the square root of the witness~\cite{zms26}.

We give an argument for the complete floating-point forward pass of a transformer language model,
honest-verifier zero knowledge under an explicit masking condition, that is succinct, whose soundness is analysed against quantum adversaries, and that
runs on two processor cores. It proves the \emph{correctly rounded} semantics of
\bfs{} inference, in which every dot product is computed exactly and rounded once; this semantics
does not depend on the summation order of the hardware and is at least as accurate as standard
kernels~\cite{zms26}. The interactive argument for this relation reduces every matrix product to one
exact integer identity, checked by a sumcheck, and one lookup-based rounding gadget per output
(\cref{sec:arg}). Our contribution is its compilation into a succinct, post-quantum argument, and
three obstacles make this more than a change of commitment scheme. First, a proving phase commits to
dozens of tensors, each encoded as up to fifteen tables, and its steps produce several evaluation
claims on each table; opening every table with its own polylogarithmic proof would multiply a
constant of hundreds of kilobytes by the number of tables. Second, memory is scarce: the complete
GPT-2 forward pass commits to \vCommitted{} field elements and a single block phase to about
$2.9\cdot10^8$, and a FRI-type commitment to one polynomial per phase would need the Reed--Solomon
encoding of the whole phase, several times larger than the seven gigabytes of our machine. Third,
over the quadratic extension of the Goldilocks field the lookup and proximity rounds have soundness
errors near $2^{-100}$, and the quantum Fiat--Shamir bound, which is quadratic in the number of oracle
queries, then leaves no meaningful security margin. \Cref{tab:contrib} summarizes how we address
them.

\begin{table}[t]
\centering\footnotesize\setlength{\tabcolsep}{2pt}
\caption{Contributions of this paper.}\label{tab:contrib}
\begin{tabular}{@{}>{\raggedright}p{1.7cm}<{\strut}>{\raggedright\arraybackslash}p{5.55cm}<{\strut}l@{}}
\toprule
contribution & content & where\\
\midrule
row-folded hiding commit\-ment & tables of a phase are rows of an interleaved Reed--Solomon code, as in
Ligero~\cite{ligero17}; one random row combination is opened by a BaseFold-style folding
protocol~\cite{basefold24} whose first oracle is virtual; small tables share packed rows; hiding by
random extension symbols per row and one masking row over the extension field & \cref{sec:pcs}\\
\specialrule{0.2pt}{0pt}{0pt}
batched opening & two masked sumchecks reduce all claims on all tables of a phase, at arbitrary
points, to one claim about one row combination & \cref{sec:open}\\
\specialrule{0.2pt}{0pt}{0pt}
security analysis & soundness and hiding of the opening, including a uniform proximity combination;
a round-by-round state function with every challenge below $2^{-128}$ over $\K=\Fp[w]/(w^3-7)$, hence
nominal 128-bit classical and 64-bit quantum query exponents by~\cite{bcs16,cms19}; zero knowledge of
the complete argument under an explicit masking condition & \cref{sec:security}\\
\specialrule{0.2pt}{0pt}{0pt}
implemen\-tation & Rust prover with vocabulary streaming, coset transforms in a cache-friendly layout
and lazy lifting of base-field tables; the complete model fits in \vNewPeak{} on two cores &
\cref{sec:impl}\\
\specialrule{0.2pt}{0pt}{0pt}
evaluation & comparison with a square-root-size baseline, the commitment in isolation, row length,
depth, security level, and \vAttacks{} tampering and cheating attacks & \cref{sec:eval}\\
\bottomrule
\end{tabular}
\end{table}

For the complete GPT-2 small forward pass on a 16-token prompt, the proof occupies \vNewProof{}
and is verified in \vNewVerify{} seconds on two cores. Our baseline, the same argument with a Ligero-type
commitment whose proof grows with the square root of the data~\cite{zms26}, needs \vOldProof{} and
\vOldVerify{} seconds; our proof is \vShrink{} times smaller. The prover takes \vNewProveMin{} minutes,
\vSlow{} times the baseline, with a peak memory of \vNewPeak{}. Proof size grows by about
\vPerBlock{} per transformer block, and the verifier rejected every one of the \vAttacks{} attacks we
tried, from single altered proof elements to cheating provers that recompute the whole downstream
computation from one wrong value.

Quantum security refers to the soundness of the Fiat--Shamir transform in the quantum random-oracle
model; we do not claim zero knowledge against quantum verifiers. Zero knowledge of the complete
argument is proved under an explicit masking condition on the joint distribution of the revealed
evaluations (\cref{def:hyp}), which we state but do not prove for the complete schedule: per-claim
rank arguments do not suffice, because views fix coordinates and several revelations share pads. The
contribution on privacy is therefore this conditional theorem; the hiding of the commitment and its
opening and the random-oracle simulation need no further assumption. The security
levels are nominal query exponents of the compiler theorems, whose absolute constants we do not
evaluate. The relation states that \emph{some} parameters of the published architecture produce the
output under the canonical semantics and the published tables of the unary maps; binding the proof to
a previously published model is a separate step (\cref{sec:discussion}). The architecture is padded
to powers of two, and the padded parameters are not constrained. Proof size is polylogarithmic in the
data of a phase when the number of rows is fixed; our implementation caps the row length at $2^{19}$
because of memory, and the proof of the largest phases is dominated by opened columns of a few hundred
rows, a cost we quantify in \cref{sec:eval}. \Cref{sec:prelim} fixes the threat model and the tools,
\cref{sec:arg} describes the interactive argument, \cref{sec:pcs} the commitment and its batched
opening, \cref{sec:security} the security analysis, \cref{sec:impl} the implementation and
\cref{sec:eval} the evaluation; \cref{sec:related,sec:discussion} discuss related work and limitations.

\section{Model and Preliminaries}\label{sec:prelim}

\subsection{Threat Model and Goals}
A \emph{prover} (the model owner) holds the parameters $\theta$ of a transformer whose architecture,
number formats and nonlinear tables are fixed by a public plan $\mathcal P$. On a public prompt
$\tau$ it publishes the logits $y$ of the last position and a proof $\pi$. A \emph{verifier} (a
client, an auditor or a contract) accepts or rejects. A malicious prover may deviate arbitrarily
and may choose $\theta$, $\tau$-dependent witnesses and every message adaptively; it has access to
the hash function as a random oracle, classically or in superposition. A verifier is honest but
curious: it follows the protocol and tries to learn about $\theta$ and the intermediate tensors from
the proof. We require \emph{soundness}, meaning that no efficient prover makes the verifier accept
unless the statement is in the relation $\mathcal R_{\mathrm{model}}$ of \cref{sec:relation}, that is,
unless some parameters of the published architecture and formats map $\tau$ to $y$ under the
canonical correctly rounded semantics; \emph{zero knowledge}, meaning that the view of the verifier
can be simulated from $(\mathcal P,\tau,y)$; \emph{succinctness}, meaning that proof size and
verification time are polylogarithmic in the size of the witness for a fixed architecture, apart
from reading the public statement; and \emph{post-quantum security}, meaning that soundness holds,
at a stated level, against provers that query the hash function in superposition.
Binding a proof to a previously published commitment of $\theta$ is orthogonal: the parameters are
committed afresh in every proof, and a deployment that publishes a model commitment once would add an
equality check between it and the per-proof commitment (\cref{sec:discussion}).

\subsection{Notation and Tools}
$p=2^{64}-2^{32}+1$ and $\K=\Fp[w]/(w^3-7)$; since $p\equiv1\pmod3$ and $7^{(p-1)/3}\ne1$, the
element $7$ is not a cube and $\K$ is a field with $|\K|=p^3\approx2^{192}$. The Frobenius map acts
as $w\mapsto\zeta w$ with $\zeta=7^{(p-1)/3}$, which gives inverses in $\K$ by norms. For a table
$f:\{0,1\}^\nu\to\Fp$ (index $i=\sum_j x_j2^{\nu-1-j}$, first coordinate most significant), $\tilde f$
denotes its multilinear extension and $\eq(a,x)=\prod_j(a_jx_j+(1-a_j)(1-x_j))$. The
\emph{M\"obius transform} $\Mob(f)$ is the vector of monomial coefficients of $\tilde f$, such that
$\tilde f(x)=\sum_{s}\Mob(f)_s\prod_{j:\,s_j=1}x_j$; it is computed in $O(\nu2^\nu)$ additions.

$\RS[n,k]$ is the Reed--Solomon code of evaluations on the subgroup of order $n$ generated by
$\omega$ of polynomials of degree below $k$; its rate is $\rho=k/n$ and its relative distance
$1-\rho$. A matrix whose rows are codewords is a codeword of the interleaved code; a matrix is
$\delta$-close to it if its columns agree with some codeword matrix on a set of at least
$(1-\delta)n$ positions (\emph{correlated agreement}).

The sumcheck protocol~\cite{lfkn92} reduces a claim $\sum_{x\in\{0,1\}^\nu}F(x)=H$ for a polynomial
$F$ of individual degree $d$ to a claim on $F(r)$ at a random point $r\in\K^\nu$; in each round the
prover sends a univariate polynomial of degree $d$, and a false claim survives a round with
probability at most $d/|\K|$. A \emph{zero-check} proves that a polynomial constraint $C(f(x))=0$ holds
for every $x\in\{0,1\}^\nu$ by the sumcheck of $\eq(r,x)\,C(f(x))$ for a random $r$, with an additional
error $\nu/|\K|$. A \emph{lookup} proves that every entry $f_i$ of a table lies in a public table
$(t_j)$; LogUp~\cite{haboeck22} reduces it, for a random $\xi$, to the identity
$\sum_i(\xi-f_i)^{-1}=\sum_jm_j(\xi-t_j)^{-1}$ with committed multiplicities $m_j$ and committed helper
tables for the inverses, with error $(N+T)/|\K|$ for $N$ lookups into $T$ rows. Lookups of tuples are
compressed to single values by a random linear combination.

A public-coin interactive argument has \emph{round-by-round soundness error}
$\varepsilon_{\mathrm{rbr}}$ if there is a set of ``doomed'' partial transcripts containing every
initial transcript of a false statement such that, from any doomed transcript, every prover message
leads with probability at least $1-\varepsilon_{\mathrm{rbr}}$ over the next verifier challenge to a
doomed transcript, and full doomed transcripts are rejected. The BCS
transformation~\cite{bcs16} compiles a public-coin interactive oracle proof into a non-interactive
argument by committing to oracles with Merkle trees and deriving challenges from a hash function.
For an adversary making $t$ random-oracle queries, its soundness error is $O(t\,\varepsilon_{\mathrm{rbr}}+t^2/2^{\lambda_h})$
classically~\cite{bcs16} and $O(t^2\varepsilon_{\mathrm{rbr}}+t^3/2^{\lambda_h})$ in the quantum random-oracle
model~\cite{cms19}, where $\lambda_h$ is the output length of the hash function. Our argument is a
public-coin interactive protocol in which every oracle is a Reed--Solomon-encoded matrix or folded
codeword committed by a Merkle tree; these results apply to it once
$\varepsilon_{\mathrm{rbr}}$ is bounded (\cref{sec:security}). We use BLAKE3~\cite{blake3} with
256-bit output.

\section{The Interactive Argument for Floating-Point Inference}\label{sec:arg}

This section describes the interactive argument that the rest of the paper compiles: the relation
it proves, the protocol steps for matrix products and element-wise layers, how the steps are
grouped into phases, how the argument hides the witness, and the interface through which it
uses a polynomial commitment. The relation and the protocol steps follow the correctly rounded
construction of~\cite{zms26}; we restate them here, with the soundness errors that
\cref{sec:security} needs, for self-containedness. The commitment that the
steps use is the subject of \cref{sec:pcs}.

\subsection{Number Formats and Canonical Semantics}\label{sec:formats}

\emph{Formats.} All tensors are stored in binary formats with an 8-bit significand. For integers
$e_0$ and $H\ge1$ let
\[
 \mathsf{Fl}(e_0,H)=\{\sigma M2^{Q+e_0}:\ \sigma\in\{\pm1\},\ M\in[256],\ Q\in[H]\}.
\]
The finite \bfs{} numbers form $\mathsf{Fl}(-133,254)$; a format with a smaller $H$ is \bfs{}
restricted to an exponent window of $H$ binades, with gradual underflow at $2^{e_0}$. Every element has
a unique \emph{canonical} triple $(\sigma,M,Q)$ with $M\ge128$ or $Q=0$, and $\sigma=+1$ if $M=0$ (zero is
represented once, as $+0$); the spacing of the format at that element is $u=2^{Q+e_0}$. All tensors of our
plans use windowed formats with $H=48$, chosen from calibration data; the full \bfs{} range ($H=254$,
not a multiple of the bucket width below) would need a partial top bucket with a range check, which we
have not implemented; hence the relation is stated for the windowed formats. $\mathsf{RN}(v)$ denotes rounding of a real number $v$ to the
nearest element, ties to an even significand; it is undefined if $|v|$ reaches the overflow
threshold $(255+\frac12)2^{H-1+e_0}$. Each tensor of the model has a public format, fixed once from
calibration data.

\emph{Canonical semantics.} A hardware matrix-multiplication kernel accumulates rounded partial
sums in an order that depends on the device, the library and the tiling, and different orders give
different results for the same operands. A relation that admits all of them is either tied to one
kernel or admits several outputs for one input. The relation proved here uses instead the
\emph{correctly rounded} product with fused bias:
\begin{equation}\label{eq:cr}
 C_{ij}=\mathsf{RN}\Bigl(\textstyle\sum_{l}A_{il}B_{lj}+b_j\Bigr),
\end{equation}
in which the dot product is computed exactly and rounded once. Its value does not depend on any
order of evaluation; for every output entry it is the representable value nearest to the exact dot
product, hence at least as close to it as the output of any accumulating kernel for that entry
(this is a statement per operation, not about the accuracy of the whole network); and it can be
computed on standard hardware with an exact integer product of the significands. It is not
bit-identical to a native kernel: the argument certifies the canonical computation, which the server
must therefore run. Every other operation of the
model (sums, products, unary maps, reductions) is defined in the same way: one exact computation
followed by one correct rounding. We call the resulting forward pass the \emph{canonical} forward
pass.

\subsection{Matrix Products}\label{sec:bucket}

\emph{Exact products by exponent bucketing.} 
A correctly rounded product requires the exact value of $v_{ij}=\sum_lA_{il}B_{lj}+b_j$, an integer
multiple of $2^{e_A+e_B}$ that can have hundreds of bits. The argument avoids committing to it by
splitting every exponent into a \emph{bucket} and a remainder. Fix a bucket width $w_b$ (we use
$w_b=12$) and $\beta=2^{w_b}$. The plan must satisfy three \emph{alignment conditions}, which the verifier
checks on the public formats: $w_b$ divides every $H$; $e_C-e_A-e_B=w_bd$ with $d\ge1$; and, if a bias is
present, $e_b-e_A-e_B=w_bd_b$ with $d_b\ge0$. The last two make $v_{ij}$ an integer multiple of
$2^{e_A+e_B}$ and the output spacing below an integer multiple of $\beta$ in these units. An element with canonical triple $(\sigma,M,Q)$ and $Q=w_bg+r$, $r<w_b$, is encoded by its
\emph{limb} $X=\sigma M2^r$, an integer of absolute value below $2^{19}$, and the one-hot indicator
of its bucket $g$. A tensor of $n$ entries in a format with $G=H/w_b$ buckets is thus committed as
$1+G$ tables over $\Fp$.

For operands $A$, $B$ with limbs $X^A,X^B$ and buckets $g^A,g^B$, the product splits into
$T_D=G_A+G_B-1$ \emph{limb products}
\[
 D^{(t)}_{ij}=\textstyle\sum_l\ \sum_{g+h=t}X^A_{il}[g^A_{il}=g]\,X^B_{lj}[g^B_{lj}=h],
\]
each an integer matrix product with entries below $k\,2^{38}<p/2$ for inner dimensions $k\le8192$, and
$v_{ij}=2^{e_A+e_B}\bigl(\sum_tD^{(t)}_{ij}\beta^t+\text{bias term}\bigr)$. With the matrix polynomials
$A_z=(X^A_{il}z^{g^A_{il}})$ and $B_z=(X^B_{lj}z^{g^B_{lj}})$ one has $A_zB_z=\sum_tz^tD^{(t)}$; the
prover commits to the $D^{(t)}$, and the verifier checks this identity at a random $z\in\K$ by one
sumcheck over the inner dimension and two sumchecks that reduce the evaluations of $A_z$ and $B_z$ to
evaluations of the committed limb and indicator tables.

\begin{lemma}[Product check~\cite{zms26}]\label{lem:product}
If some committed $D^{(t)}_{ij}$ differs from the true limb product modulo $p$, the verifier of the
product check accepts with probability at most $(T_D-1+4\nu_m+4\nu_n+8\nu_k)/|\K|$, where
$\nu_m,\nu_k,\nu_n$ are the numbers of variables of the three dimensions. Since $|D^{(t)}_{ij}|<p/2$,
equality modulo $p$ determines the integer.
\end{lemma}

The proof is the Schwartz--Zippel lemma for the polynomial $\sum_tz^t(\hat D^{(t)}-D^{(t)})$ of degree
$T_D-1$, followed by the matrix-multiplication sumcheck of~\cite{thaler13} and the soundness of the
two reducing sumchecks, whose summands have degree $3$ in each variable. Its cost is independent of
the inner dimension: the prover commits to $T_D$ values per output entry, not to the $k$ products of
the dot product.

\emph{The rounding gadget.}\label{sec:gadget} Given the exact integer $N=\sum_tD^{(t)}\beta^t+X^b\beta^{g^b+d_b}$ of an entry, the gadget enforces
$c=\mathsf{RN}(N2^{e_A+e_B})$ for the committed output $c$. In units of $2^{e_A+e_B}$ the output is
$X\beta^\tau$ for its limb $X$ and $\tau=g+d\ge1$, and its spacing is $U=2^r\beta^\tau$, hence $U/4$ is an
integer. Correct rounding is equivalent to a range condition on the residual $V=\sigma N-(M-\frac12)U$,
namely $0\le V\le U$, with $V\ge U/4$ exactly when $M=128$ and $Q>0$ (the lower boundary of a normal
binade, where the spacing below $c$ halves; the smallest normal value, $M=128$ and $Q=0$, has a
subnormal predecessor at the full spacing), and with strict inequalities when $M$ is odd (ties go to
the even neighbour). At the largest element of the format, $M=255$ is odd, and the strict upper
inequality also excludes overflow. Per output entry, the prover commits three groups of values. The first is the
encoding of $c$ with its attributes (sign, $2^r$, parity of $M$, and flags for $M=128$, $M<128$ and
$r=0$), which a lookup into a public table of $3327$ rows ties to the limb. The second is a
decomposition of $V$ into a top bit, a quarter-digit, a range digit and $T_b$ digits in base $\beta$,
constrained by lookups and by products with the bucket indicators to represent a number in $[0,U]$,
together with an inverse that certifies $V\notin\{0,U\}$ when $M$ is odd. The third consists of
$n_c=4$ digits in $[\beta]$ for each signed carry $c_t=\sum_{u<n_c}c_{t,u}\beta^u-\beta^{n_c}/2$, $0\le t<T_c-1$, with
the fixed endpoints $c_{-1}=c_{T_c-1}=0$, subject to
\[
 e_t+c_{t-1}-\beta c_t=0\quad\text{in }\Fp,\qquad 0\le t<T_c .
\]
Here $e_t$ is the coefficient of $\beta^t$ in $2N-(2X-\sigma2^r)\beta^\tau-2\sigma\hat V$, where $\hat V$ is the
value of the committed decomposition of $V$; the identity
$(2X-\sigma2^r)\beta^\tau=2\sigma(M-\frac12)U$ makes $\sum_te_t\beta^t=2\sigma(V-\hat V)$. All constraints have degree at most
$5$. With $\Xi=255\cdot2^{11}$ bounding the limbs, $|e_t|\le E_{\max}=2k\Xi^2+4\Xi+2\beta^2+4\beta$, and for $k\le8192$,
$\beta=2^{12}$, $n_c=4$ we have $E_{\max}+(\beta+1)\beta^4/2<5.9\cdot10^{17}<p$ and $E_{\max}/(\beta-1)<\beta^4/2$; hence every equation of the chain holds over
the integers and the carries exist, and the endpoints make it telescope to $\sum_te_t\beta^t=0$, hence $V=\hat V$. The decomposition constraints then yield the range
conditions on $V$, hence $c=\mathsf{RN}(v)$. \Cref{sec:sup-gadget} of the supplementary material lists all
lookups and constraints and proves completeness and soundness case by case, including zero,
subnormal outputs, the smallest normal value, binade boundaries, ties and the largest value. For the formats of GPT-2
this costs $52$ to $62$ committed field elements and $32$ to $42$ lookups per output entry, independent of
the inner dimension.

\subsection{Element-Wise Layers, the Model Relation and Phases}\label{sec:elem}\label{sec:relation}

The other operations of a transformer block use the same two ingredients. Sums, differences and
element-wise products are exact integer identities between limbs, aligned by the bucket
indicators, followed by the rounding gadget. Unary maps (GELU, the exponential of the softmax,
reciprocals and inverse square roots) are public tables of input--output pairs, one row per
representable input of the input format, and are proved by lookup; the table is published as part
of the plan, and the relation refers to these tables rather than to the real functions. Row sums and
row dot products are matrix products with a vector of ones or with a diagonal. LayerNorm and the
causal softmax are written in a canonical form, a fixed sequence of such operations with one
rounding each. LayerNorm of a row $x$ with $D=768$ active coordinates, stabilizer $\epsilon=10^{-5}$ and affine
parameters $(g,b)$ is the sequence $z=\mathrm{RN}(xC)$, $q=\mathrm{RN}(\sum_jz_j^2+\epsilon_b)$, $r=\mathrm{RN}(\sqrt{D/q})$ (a public table),
$t=\mathrm{RN}(z\,r)$, $h=\mathrm{RN}(t\circ g+b)$, where $C$ is the public matrix $3I-\frac1{256}J=3(I-\frac1DJ)$ on the active
coordinates and zero elsewhere (its entries are dyadic, unlike $1/768$) and $\epsilon_b$ is the public constant
$9D\epsilon$ in its format. In exact arithmetic $z=3(x-\mu)$, $q=9D(v+\epsilon)$ with $v$ the variance and
$t=(x-\mu)/\sqrt{v+\epsilon}$: the factor $3$ is compensated by $9D\epsilon$ and by the table; padded coordinates
enter no statistic. This rounded sequence \emph{is} the canonical semantics. The maximum of a softmax row is a committed one-hot selector whose selected entry is
checked to dominate the row.

Tensors are chained without copying: the input of an operation is a \emph{view} of a committed
tensor (a slice, a transpose, a fixed head or position), whose multilinear extension at a point is
an evaluation of the committed tensor at a point whose coordinates are a permutation of the given
ones and fixed Boolean values. A view therefore turns a claim about an operand into a claim about a
committed table, with no additional proof.

A public \emph{plan} $\mathcal P$ fixes the architecture of GPT-2 small, padded to powers of two (16
heads instead of 12, widths 1024 and 4096 instead of 768 and 3072), the views between tensors, the
format of every tensor and the tables of every unary map. For a prompt $\tau$ of $T$ tokens and a
vector $y$ of $50{,}257$ logits, the relation $\mathcal R_{\mathrm{model}}$ contains
$((\mathcal P,\tau,y);w)$ when the witness $w$ consists of parameters $\theta$, encoded in their
formats, and of all tensors of the canonical forward pass on $\tau$ with parameters $\theta$, such that
no value leaves its format and $y$ is the last row of the logits. The parameters at padded
coordinates are not constrained to vanish, and the relation is that of the widened network. A public
mask and one more zero-check forcing them to zero would restrict it to GPT-2 itself: with zero padded
parameters, the padded coordinates of the residual stream, of the LayerNorm outputs, of the MLP
activations and of the head outputs stay zero by induction over the operations, and LayerNorm ignores
them. Not every intermediate tensor vanishes: a padded head has zero scores and hence the nonzero
uniform softmax weights $1/T'$ over its $T'$ unmasked positions, but its values are zero, hence its output
is zero. We have not implemented this check. Three further limits of the relation are deliberate
and should be kept in mind when it is used: it states that \emph{some} parameters of the given
architecture and formats produce $y$, since the parameters are committed afresh in every proof rather
than bound to a previously published model; it refers to the published tables of the unary maps, not to
the real functions they approximate; and it certifies the canonical semantics, not the output of a
particular native kernel.

The argument runs in \emph{phases} that share one transcript: the embedding, one phase per block, the
final LayerNorm, and one phase per chunk of $2^{13}$ vocabulary rows (seven for GPT-2). Within a
phase the prover commits to the tensors it produces, the verifier sends the lookup challenges, the
prover commits to the lookup helper tables, and the steps of the phase run as sumchecks. A tensor read
by a later phase (the output of a block, the final LayerNorm, the vocabulary chunks) keeps its
commitment, and every commitment is opened once, at the end of the last phase that reads it. The
embedding gathers the rows of the public token indices from the committed vocabulary, and the
logits of the last position are compared with the public $y$ by a check whose public side the
verifier evaluates itself.

\subsection{Hiding the Witness}\label{sec:zkarg}

The verifier sees sumcheck messages, evaluations of committed tables and Merkle data. Four
mechanisms keep these independent of the witness.

\emph{Pad variable.} Every committed table has one more variable than its data: the half with pad bit
$0$ holds the data and the half with pad bit $1$ is uniformly random. Every claim about a table is made
at a point $(q_y,q)$ whose pad coordinate $q_y$ is a verifier challenge, and the claimed value is
$(1-q_y)\cdot\tilde f_{\mathrm{data}}(q)+q_y\cdot\tilde\pi(q)$, where $\tilde\pi(q)$ is an $\Fp$-linear function of the
uniform pad entries. It is uniform in $\K$ only if this function is onto $\K$, which requires at least
two uniform coordinates of $q$ outside $\Fp$ (\cref{lem:onto}); a single pad entry does not suffice
(\cref{sec:sup-zk} of the supplementary material). Every committed table of our plan has at least $16$ entries, but views that fix
coordinates reduce the free coordinates of a claim, and several claims share pads; the joint
distribution of all revealed values is what condition $\mathsf H$ below requires.

\emph{Masked sumchecks.} Every sumcheck is masked in the manner of Libra~\cite{libra19}. For a claim
$\sum_xF(x)=H$ over $\nu$ variables, the prover takes $G(x)=\sum_ig_i(x_i)$, each $g_i$ a polynomial of degree
$7$ with coefficients in $\K$ read from $\nu$ consecutive slots of the phase's \emph{mask pool}, announces
$\Gamma=\sum_xG(x)$, receives $\rho\in\K\setminus\{0\}$, and runs the sumcheck for $\sum_x(F+\rho G)(x)=H+\rho\Gamma$ with
messages of degree $7$; at the final point $r$ it announces $\gamma=G(r)$, and the verifier continues with
the claim $F(r)=g_{\mathrm{last}}(r_{\mathrm{last}})-\rho\gamma$. A wrong $\Gamma$ or a false $H$ survives the choice of
$\rho$ with probability at most $1/(|\K|-1)$, because $\Gamma$ is fixed before $\rho$; a wrong $\gamma$ is caught by the pool
check. The pool is a Ligero-type hiding commitment to three base-field tables holding the coefficients of all
slots ($8$ per slot, at most $2^{13}$ per table), plus three pad tables; slots are used once. At the end of
the phase all announced $\gamma_j=\langle U,\Omega_j\rangle$ are batched by a challenge $\lambda$ into
$\sum_j\lambda^j\gamma_j=\langle U,\Omega_\lambda\rangle$; the prover announces $\tau=\langle d,\Omega_\lambda\rangle$ for the pad vector $d$, receives
$\rho'\ne0$, reveals $u=U+\rho'd$, and the verifier checks $\langle u,\Omega_\lambda\rangle=\sum_j\lambda^j\gamma_j+\rho'\tau$ and $250$ column
queries (\cref{sec:sup-lookup} of the supplementary material).

\emph{Zero sums.} A claim about the data half alone would reveal data. Every check is therefore
written as a sum whose claimed value is $0$, weighted by $\eq((0,r),(y,x))$, which vanishes on the
pad half; the product check of \cref{lem:product} becomes one masked sumcheck over the batch, row,
column and inner variables whose claimed sum is $0$. Values are revealed only at the final points of
sumchecks, whose pad coordinates are uniform.

\emph{Hidden lookups.} Every public table of a phase carries a distinct \emph{tag} $\iota$, and a lookup of a
tuple $(a_1,\dots,a_s)$, $s\le7$, into the table with tag $\iota$ is compressed to $\iota+\sum_{k\le s}\gamma^ka_k$, such that
tuples of different tables cannot substitute for each other. The witness tuples are committed with the
phase's tensors and the multiplicity table $m$ before the challenges $\gamma,\xi$; after them, the prover commits
to the helper tables $h_\ell=(\xi-f_\ell)^{-1}$ of every lookup $\ell$ and $h_T=m/(\xi-t)$ of the concatenated
compressed table $t$. The verifier checks $h_\ell\cdot(\xi-f_\ell)=1$ and $h_T\cdot(\xi-t)=m$ by masked zero sums
(a pole $\xi\in\{f_i,t_j\}$ makes the first constraint unsatisfiable), and the LogUp
identity~\cite{haboeck22} $\sum_\ell\sum_xh_\ell(x)=\sum_xh_T(x)$ by one masked sumcheck over the union of all lookup
domains, with claimed sum $0$ for the difference; no helper sum is revealed.

\begin{definition}[Masking condition]\label{def:hyp}
Let $V(\Pi)$ be the vector of all distinct evaluations revealed in the transcript (claim values, factors
of product checks and the $y_e$ of the openings), a polynomial of degree at most two in the pads $\Pi$, and
let $\chi$ denote the verifier's coins. The \emph{masking condition} $\mathsf H(\varepsilon_{\mathsf H})$ holds if, for
every witness, the statistical distance between $(\chi,V(\Pi))$, with uniform $\chi$ and $\Pi$, and $(\chi,V^\ast)$,
with $V^\ast$ uniform and independent of $\chi$, is at most $\varepsilon_{\mathsf H}$.
\end{definition}

Uniform marginals do not suffice: a pair $(R,R+d)$ with uniform $R$ has uniform marginals and reveals $d$, and
reused pads, several views of one tensor and product-check factors can create such dependencies. A
sufficient condition is an order of the revealed values in which each value, conditioned on the
earlier ones, is an affine function, onto $\K$ (rank three over $\Fp$), of pad entries that no earlier
value uses. Constructing such an order for the complete schedule of GPT-2 is open. We therefore state
zero knowledge of the complete argument \emph{conditionally} on $\mathsf H$, and prove that the new
commitment and opening add no further condition (\cref{sec:zk}).

\subsection{The Interface to the Commitment}\label{sec:interface}

At the end of every phase the verifier holds \emph{claims}
\[
 \tilde f_{c,j}(z_k)=v_{c,k,j},\qquad j<n_c,\ k<K_c,
\]
on the $n_c$ tables of every commitment $c$ that is opened in the phase, at $K_c$ points $z_k$; all
tables of one commitment are claimed at the same points, and the pad coordinate of every point is
uniform. The soundness of the steps above holds for any commitment that binds the prover to tables
consistent with all accepted claims, and their zero knowledge for any commitment whose openings
reveal nothing beyond the claimed values. \Cref{sec:pcs} gives such a commitment.

\section{A Row-Folded Hiding Commitment}\label{sec:pcs}

\Cref{fig:overview} summarizes the construction. Fix a row length $c=2^\ell$, an extension length
$e$, a code length $w=8c$ and a number of queries $Q$; we use $e=512$, $Q=189$ and choose $\ell\le19$
per phase (\cref{sec:impl}).

\begin{figure}[t]
\centering\small
\fbox{\begin{minipage}{0.95\columnwidth}
\textbf{Commit} (per group of tables): lay the tables out as data rows of length $c$ (large tables
in whole rows, small tables packed); append six random masking rows; encode every row $r$ as
$\mathrm{Enc}(r)=\RS[w,2c]$-codeword of $(\Mob(r)\,|\,\mathrm{ext}_r\,|\,0)$; hash column pairs
$(t,t+w/2)$ into a Merkle tree.\\[2pt]
\textbf{Open} (end of a phase, all groups opened in it):\\
1. per commitment, a masked sumcheck over the row variables reduces its claims to
$\langle u_c,w_c\rangle=s_c$ for one row combination $u_c$;\\
2. one masked sumcheck over the $\ell$ column variables reduces all of them to the point $\beta$;
the prover reveals every $\tilde u(\beta)$;\\
3. for $W=U^\star+\theta Z$, where $U^\star=\sum\kappa'^{e}u_e$ plus masking rows and $Z$ is a
combination of all rows with uniform coefficients, a folding sumcheck proves $\tilde W(\beta)$; the
first oracle is virtual (combinations of opened columns), the folded codewords are committed;
$Q$ queries open column pairs and folded pairs.
\end{minipage}}
\caption{The row-folded commitment and its batched opening.}\label{fig:overview}
\end{figure}

\subsection{Commitment}
\emph{Layout.} The tables of a group (\cref{sec:impl}) are placed in data rows of length $c$. A
table of length $n\ge c$ occupies $n/c$ consecutive rows; its row index is given by its first
$\log(n/c)$ coordinates, which include the pad variable. The tables of a commitment with $n<c$ are
packed: with $m=\min(2^{\lceil\log n_c\rceil},c/n)$, table $p$ is placed in row $r_0+\lfloor p/m\rfloor$ at
offset $o+(p\bmod m)n$, where the block of $mn$ entries starts at an offset $o$ divisible by $mn$.
Blocks are placed in decreasing order of size, hence they are aligned and leave no gaps except at the
end of a row. Six uniformly random rows $M_{g,0},\dots,M_{g,5}\in\Fp^c$ follow the data rows of group $g$; they form the
two uniform rows $M_g,M'_g\in\K^c$ of stage~3.

\emph{Encoding.} A row $r\in\Fp^c$ becomes the message $(\Mob(r)\,|\,\mathrm{ext}_r\,|\,0^{c-e})\in\Fp^{2c}$,
where $\mathrm{ext}_r$ consists of $e$ uniformly random symbols, and is encoded in $\RS[w,2c]$, of
rate $1/4$. The encoding is computed as eight transforms of length $c$: on the coset
$\omega^{i}\langle\omega^8\rangle$ the term $x^c\,\mathrm{ext}(x)$ equals $\omega^{ic}\mathrm{ext}(x)$, hence
the codeword on coset $i$ is the transform of $(\Mob(r)_s+[s<e]\,\omega^{ic}\mathrm{ext}_s)\,\omega^{is}$.

\emph{Merkle tree.} Leaf $L<w/2$ is the hash of the two columns at positions $t_L$ and $t_L+w/2$ (the
points $x$ and $-x$), for a fixed bijection $L\mapsto t_L$ of $[w/2]$ that makes both columns adjacent
in the transform output. The column data of a leaf is split into blocks $B_1,B_2,\dots$ of eight rows
($16$ bytes per row, the last block possibly shorter) and chained: $h_0=0^{256}$, $h_j=H(h_{j-1}\,\|\,H(B_j))$; the
leaf digest is the last $h_j$, and an inner node is $H(\mathrm{left}\,\|\,\mathrm{right})$.

\begin{lemma}[Folding]\label{lem:fold}
Let $u\in\K^{c}$ be a table and $m=(\Mob(u)\,|\,x\,|\,0)\in\K^{2c}$ for some $x\in\K^e$. For
$\sigma\in\K$, let $m'_s=m_{2s}+\sigma m_{2s+1}$, and let $u'$ be the table of $\tilde u$ with its last
coordinate set to $\sigma$. Then $m'=(\Mob(u')\,|\,x'\,|\,0)$ for the folded $x'$, and the codeword of
$m'$ satisfies, for $\pi$ the codeword of $m$ and every $t<w/2$,
\[
\pi'(\omega^{2t})=\tfrac{\pi(\omega^t)+\pi(-\omega^t)}2+\sigma\tfrac{\pi(\omega^t)-\pi(-\omega^t)}{2\omega^t}.
\]
After $\ell$ folds with $\sigma_1,\dots,\sigma_\ell$, $m=(\tilde u(\sigma_\ell,\dots,\sigma_1),\,\xi)$ for some $\xi\in\K$.
\end{lemma}
\begin{proof}
The monomial coefficients with index $2s$ and $2s+1$ belong to monomials that differ only in the
last variable; setting it to $\sigma$ adds $\sigma$ times the second to the first. The extension
symbols occupy indices $c,\dots,c+e-1$ and fold among themselves. The codeword identity is the even
and odd decomposition $\pi(x)=E(x^2)+xO(x^2)$ with $m'$ the coefficients of $E+\sigma O$.
\end{proof}

\subsection{The Batched Opening}\label{sec:open}
At the end of a phase the verifier holds claims $\tilde f_{c,p}(z_k)=v_{c,k,p}$ for every commitment
$c$ of the groups opened in the phase. All groups opened in a phase use the same row length.

\emph{Stage 1: rows.} For each commitment $c$ the verifier sends $\alpha_c,\lambda_c\in\K$. If the
tables of $c$ fill whole rows, write $z_k=(a_k,b_k)$ with $b_k\in\K^\ell$ and $\mathrm{row}_{p,a}$ for
the rows of table $p$. The parties run a masked sumcheck over the row variables $a$ for
\begin{gather*}
\textstyle\sum_a\sum_k\alpha^k\eq(a_k,a)\,\phi_k(a)=\sum_k\alpha^k\sum_p\lambda^pv_{c,k,p},\\
\textstyle\phi_k(a)=\sum_p\lambda^p\langle\eq(b_k,\cdot),\mathrm{row}_{p,a}\rangle,
\end{gather*}
which ends at a point $a^*$ with a value $s_c$. With
\begin{gather*}
\textstyle u_c=\sum_p\lambda^p\sum_a\eq(a^*,a)\,\mathrm{row}_{p,a},\\
\textstyle w_c(b)=\sum_k\alpha^k\eq(a_k,a^*)\eq(b_k,b),
\end{gather*}
the final check of the sumcheck is $\langle u_c,w_c\rangle=s_c$, which the verifier does not evaluate
but passes on. For a packed commitment there is no sumcheck: $u_c=\sum_j\lambda^{jm}\mathrm{row}_{r_0+j}$
is a fixed combination of its rows, $s_c=\sum_k\alpha^k\sum_p\lambda^pv_{c,k,p}$, and $w_c$ is supported on
the commitment's block, $w_c(o+qn+x)=\sum_k\alpha^k\lambda^q\eq(z_k,x)$ for $q<m$, $x<n$.

\begin{lemma}\label{lem:red1}
For honestly committed tables, $\langle u_c,w_c\rangle=\sum_k\alpha^k\sum_p\lambda^p\tilde f_{c,p}(z_k)$ in
the packed case, and $\langle u_c,w_c\rangle$ equals the final value of the honest stage-1 sumcheck in
the other case.
\end{lemma}
\begin{proof}
In the packed case table $p$ is in row $j=\lfloor p/m\rfloor$ and slot $q=p\bmod m$, and
$\lambda^{jm}\lambda^{q}=\lambda^p$; the entries of other tables in the same rows have weight zero. In
the other case $\sum_p\lambda^p\sum_a\eq(a^*,a)\langle\eq(b_k),\mathrm{row}_{p,a}\rangle=\sum_p\lambda^p\tilde f_p(a^*,b_k)=\phi_k(a^*)$
by multilinearity.
\end{proof}

\emph{Stage 2: columns.} The verifier sends $\kappa$. Commitments packed in the same single row have
the same $u_c$; we index the distinct combinations by $e$ and set
$W_e=\sum_{c\mapsto e}\kappa^c w_c$. The parties run one masked sumcheck over $\ell$ variables for
$\sum_b\sum_eU_e(b)W_e(b)=\sum_c\kappa^cs_c$, ending at $\beta\in\K^\ell$. The prover sends
$y_e=\tilde U_e(\beta)$ for every $e$, and the verifier checks $\sum_ey_e\tilde W_e(\beta)$ against the
final value, computing $\tilde W_e(\beta)$ from the claim points in $O(\sum_cK_c\ell)$ operations.

\emph{Stage 3: one combination, tested for proximity.} The verifier sends $\kappa'$; the claim is
$\tilde U(\beta)=y$ for $U=\sum_e\kappa'^eU_e$ and $y=\sum_e\kappa'^ey_e$, where $U$ is a combination of data
rows with public coefficients $\gamma_{g,r}$. Every group $g$ carries six masking rows, uniform in
$\Fp^c$ with uniform extensions; we write $M_g=M_{g,0}+wM_{g,1}+w^2M_{g,2}$ and
$M'_g=M_{g,3}+wM_{g,4}+w^2M_{g,5}$, both uniform in $\K^c$. The prover sends $\mu_g=\tilde M_g(\beta)$ for
every group and receives $\lambda'\in\K\setminus\Fp$; this fixes
\begin{gather*}
\textstyle U^\star=\sum_{g,r}\gamma_{g,r}\mathrm{row}_{g,r}+\sum_g\lambda'^{\,g+1}M_g,\\
\textstyle y^\star=y+\sum_g\lambda'^{\,g+1}\mu_g .
\end{gather*}
The verifier then sends uniform coefficients $\zeta_{g,r}\in\K$ for every data row and the first three
masking rows of every group, and $\zeta'_g\in\K$ per group, which define the \emph{proximity combination}
$Z=\sum_{g,r}\zeta_{g,r}\mathrm{row}_{g,r}+\sum_g\zeta'_gM'_g$. The prover sends $z=\tilde Z(\beta)$ and
receives $\theta\in\K\setminus\{0\}$. The parties now prove $\tilde W(\beta)=y_W$ for
\[
 W=U^\star+\theta Z,\qquad y_W=y^\star+\theta z,
\]
whose message $m_W=(\Mob(W)\,|\,\mathrm{ext}_W\,|\,0)$ is the same combination of the row messages. They
run the sumcheck for $\sum_b\tilde W(b)\eq(\beta,b)=y_W$ binding the last coordinate first; in round
$i$ the prover sends the quadratic round polynomial, receives $\sigma_i$, folds $m_W$ and its codeword by
\cref{lem:fold} and, for $i<\ell$, commits to the folded codeword with a Merkle tree over pairs. After
round $\ell$ it sends the two remaining coefficients $(\eta_0,\eta_1)$, and the verifier checks the last
round against $\eta_0\cdot\eq(\beta,(\sigma_\ell,\dots,\sigma_1))$. Finally $Q$ leaves $L_1,\dots,L_Q$ are
drawn uniformly and independently. For each, the prover opens the leaf $L_j$ of every group and the pair
of every folded codeword on the path of $t_{L_j}$, with deduplicated Merkle multiproofs. The verifier
computes the first oracle at $\pm\omega^{t_{L_j}}$ as the combination of the opened columns with the
coefficients of $W$, checks every fold, and checks the last folded value against $\eta_0+\eta_1x$.

The structured combination $U^\star$ carries the evaluation claim; the uniform combination $Z$ is there
to test the proximity of all committed rows to the code, which a structured combination alone does not
do: a combination whose coefficients ignore some row direction can be a codeword while the rows are far
from the code. Folding $W=U^\star+\theta Z$ tests both with one folding proof.

\subsection{Security of the Commitment}
Let $\delta=3/8$; since $\RS[w,2c]$ has relative minimum distance $1-2c/w+1/w=3/4+1/w>2\delta$, every word
within relative distance $\delta$ of the code has a unique nearest codeword. We call the rows of all groups
opened in a phase, data and masking rows, the \emph{stack} of the phase. The stack is \emph{jointly
$\delta$-close} if there is one set $S$ of at least $(1-\delta)w$ positions on which every row of the stack
agrees with a codeword, and \emph{jointly $\delta$-far} otherwise. Jointly close rows have unique decodings
$\hat{\mathrm{row}}$ (the codewords that agree with them on $S$), and every linear combination of them is
$\delta$-close with decoding the same combination of the decodings, because it agrees with that
combination on $S$. Note that joint closeness is stronger than closeness of every row: two rows can each
be close with disjoint error sets whose union is too large, and then their sum can decode to a codeword
that is not the sum of their decodings.

We use two correlated-agreement results of Ben-Sasson et al.~\cite{bciks20} for Reed--Solomon codes in the
unique-decoding regime, stated in our notation: (i) for words $u_0,\dots,u_m$, if
$u_0+\sum_{i\ge1}x_iu_i$ is $\delta$-close for more than a fraction $w/|\K|$ of uniform $x\in\K^m$, then
$u_0,\dots,u_m$ are jointly $\delta$-close; (ii) the same with the line $u_0+xu_1$, $x\in\K$. Let $n_g$ be the
number of groups, $E$ the number of combinations $U_e$, $K$, $n$, $r$ bounds on the number of points,
tables and row variables of a commitment, and $C$ the number of commitments opened in the phase.

\begin{theorem}[Soundness]\label{thm:sound}
Suppose that the stack of a phase is jointly $\delta$-far, or that it is jointly $\delta$-close and some
claim $v_{c,k,j}$ differs from the evaluation of the decoded table. Then the verifier accepts the opening
with probability at most
\[
\varepsilon_{\mathrm{open}}=\max(\varepsilon_{\mathrm{far}},\varepsilon_{\mathrm{close}})+\frac{\ell(w+2)}{|\K|}+(1-\delta)^Q,
\]
where $\varepsilon_{\mathrm{far}}=\frac{w+1}{|\K|}+\frac{w}{|\K|-1}$ and
$\varepsilon_{\mathrm{close}}=\frac{C(K+n+7r+1)+C+7\ell+E+2}{|\K|-1}+\frac{n_g}{|\K|-p}$ bound the two cases.
\end{theorem}
\begin{proof}
\emph{Far stack.} Regard the data rows, the first three masking rows of every group and the $\K$-rows
$M'_g$ as one stack of words over $\K$. It is jointly $\delta$-close if and only if the original stack is,
because a word over $\K$ agrees with a Reed--Solomon codeword over $\K$ on a set exactly when its three
$\Fp$-components agree with codewords over $\Fp$ on that set. $Z$ is the combination of this stack with
independent uniform coefficients. Conditioned on the first coefficient being non-zero (probability
$1-1/|\K|$), $Z$ divided by it is a uniform point of the affine space through the first word spanned by
the others, hence by (i) $Z$ is $\delta$-far except with probability $w/|\K|$, in total $(w+1)/|\K|$. Then $U^\star$ and $Z$ are
jointly $\delta$-far, and by (ii) at most $w$ values of $\theta$ make $W=U^\star+\theta Z$ $\delta$-close, i.e.\ probability
$w/(|\K|-1)$ over $\theta\in\K\setminus\{0\}$. A $\delta$-far first oracle is accepted with probability at most
$\ell(w+2)/|\K|+(1-\delta)^Q$ by the folding analysis (\cref{sec:sup-fold} of the supplementary
material), which instantiates BaseFold~\cite{basefold24} for our message layout and final message.

\emph{Close stack, false claim.} Let $\hat f$ be the decoded tables and $\hat U_e$, $\hat M_g$, $\hat Z$ the
corresponding combinations. A false claim makes $\sum_k\alpha^k\sum_j\lambda^j(v_{c,k,j}-\hat f_{c,j}(z_k))$
non-zero except with probability $(K+n)/|\K|$; a false stage-1 claim survives its masked sumcheck with
probability at most $7r/|\K|+1/(|\K|-1)$ ($\rho\ne0$), after which $\langle\hat u_c,w_c\rangle\ne s_c$ by \cref{lem:red1}; then
$\sum_c\kappa^c(\langle\hat u_c,w_c\rangle-s_c)\ne0$ except with probability $C/|\K|$; the stage-2 sumcheck
fails except with probability $7\ell/|\K|+1/(|\K|-1)$ unless some $y_e\ne\tilde{\hat U}_e(\beta)$; and then
$y\ne\tilde{\hat U}(\beta)$ except with probability $E/|\K|$ over $\kappa'$. The values $\mu_g$ are fixed before
$\lambda'$; if $y$ or some $\mu_g$ is wrong, $y^\star-\tilde{\hat U}{}^\star(\beta)$ is a non-zero polynomial of
degree at most $n_g$ in $\lambda'$ and vanishes for at most $n_g$ of the $|\K|-p$ admissible values. Then,
since $z$ is fixed before $\theta$, $y_W-\tilde{\hat W}(\beta)=(y^\star-\tilde{\hat U}{}^\star(\beta))+\theta(z-\tilde{\hat Z}(\beta))$
vanishes for at most one of the $|\K|-1$ admissible $\theta$. Finally $W$ is $\delta$-close with decoding $\hat U^\star+\theta\hat Z$, whose
evaluation at $\beta$ differs from $y_W$; the folding analysis accepts with probability at most
$\ell(w+2)/|\K|+(1-\delta)^Q$. Summing these terms, with every denominator replaced by $|\K|-1$, gives
$\varepsilon_{\mathrm{close}}$ plus the folding term. The two cases are exclusive, hence the maximum applies.
\end{proof}
This is a union bound for one complete opening; the error of each single challenge, which is what
round-by-round soundness uses, is listed separately in \cref{tab:rbr}.

The commitment is binding to the decoded tables in the usual sense of Ligero-type
commitments~\cite{ligero17,brakedown23}: unless the stack of every phase is jointly close, the opening
fails with the probability above, and if it is jointly close, the decodings are determined by the
commitments and must be consistent with every accepted claim. We do not re-derive a knowledge extractor:
the soundness of the steps of \cref{sec:arg} uses only this property, since every step reduces a false
claim about the decoded tables to a false claim at its final point (\cref{sec:rbr}).

\begin{lemma}[Surjective evaluations]\label{lem:onto}
For $\beta\in\K^\ell$ let $L_\beta:\Fp^c\to\K$, $u\mapsto\sum_x u_x\eq(\beta,x)$. Then $L_\beta$ is onto if and only if
the elements $\eq(\beta,x)$ span $\K$ over $\Fp$. If $\ell\ge2$ and $\beta$ is uniform in $\K^\ell$, this fails with
probability at most $1/p+1/p^2$. If $\ell\le1$, or if $\beta$ has fewer than two coordinates outside $\Fp$,
$L_\beta$ is not onto. A uniform vector in $\K^c$, by contrast, has a uniform evaluation at every $\beta$.
\end{lemma}

\begin{theorem}[Hiding]\label{thm:hide}
Fix the tables and the claim values, assume $2Q<e$ and $c\ge e$, and let the simulator receive the
challenges and the values $y_e$ revealed by stage~2 (hence $y=\sum_e\kappa'^{\,e}y_e$). Unless every $\zeta'_g$
vanishes, the messages of stage 3 are distributed as follows, and can therefore be sampled in this order:
$(\mu_g)_g$ and $z$ are independent and uniform in $\K^{n_g+1}$ \emph{before} conditioning on $y_W$, which is
then the function $y_W=y+\sum_g\lambda'^{\,g+1}\mu_g+\theta z$ of them; given them, the full message
$m_W=(\Mob(W)\,|\,\mathrm{ext}_W\,|\,0)$ is uniform on the affine fiber of messages whose evaluation at $\beta$ is
$y_W$; every folding message, folded codeword and the final message $(\eta_0,\eta_1)$ is a function of $m_W$
and the challenges; and the opened column pairs are uniform subject to the linear relations with $m_W$ that
the verifier checks.
\end{theorem}

The Merkle roots and authentication paths are simulated by sampling the hash values of unopened
leaves uniformly; \cref{sec:zk} bounds the probability that a distinguisher queries the hash function
at a hidden leaf input. The values revealed by stages 1 and 2 are the masked sumcheck messages,
simulatable from their claims and final values~\cite{libra19}, and the $y_e$, which are evaluations of
committed tables at points whose pad coordinate is a sumcheck challenge. These evaluations join the
claim values covered by the masking condition $\mathsf H$ of \cref{def:hyp}.

\begin{theorem}[Efficiency]\label{thm:eff}
Let $R=\sum_g(R_g+6)$ be the number of rows of the groups opened in a phase, $n_0=4c$ and $n_i=4c/2^i$ the
numbers of leaves of the group trees and of the tree of folded layer $i$, $h_i=\log_2n_i$, and $q_i\le\min(Q,n_i)$
the number of distinct queried leaves of tree $i$. The prover's messages in the opening, which form the
non-interactive proof (its challenges are derived, not sent), consist of $O(\ell+E+\sum_cr_c+n_g)$ field elements and
\[
16\,qR+48\sum_{1\le i<\ell}q_i+32\,\Bigl(n_gH_0+\sum_{1\le i<\ell}H_i\Bigr)
\]
bytes of columns, folded values and hashes, where $q=q_0$ and $H_i\le q_i\,(h_i-\lfloor\log_2q_i\rfloor+1)$ bounds the
size of a deduplicated multiproof in tree $i$. The verifier performs $O(\sum_cK_c(n_c+\ell+r_c))$ field
operations to read the claims and form the batched right-hand sides and the $\eq$-weights, $O(qR+Q\ell)$ field
operations for the queries, $Q\sum_g\lceil(R_g+6)/8\rceil$ fixed-size hash evaluations for the chained leaf
hashes and $O(n_gH_0+\sum_iH_i+Q\ell)$ for the multiproofs and folded leaves. The prover encodes every row
twice (commitment and opening) in $O(w\log c)$ operations per row and performs $O(\sum_cK_cn_c2^{\nu_c})$
operations in the reductions. In the interactive protocol the verifier also sends the $\Theta(R)$ coefficients
$\zeta$; deriving them costs $O(R)$ operations, within the $O(qR)$ term.
\end{theorem}

\emph{Succinctness.} For a phase of $N$ committed elements, a \emph{fixed} number of rows $R$ and
$c=N/R$, the bound above is $O(\lambda(R+\log^2N))$ bits for security parameter $\lambda$; this is the parameter
family in which the opening is succinct. Our implementation caps $c$ at $2^{19}$ because of memory; hence
for the largest phases $R=\Omega(N/2^{19})$ and the column part $16qR$ grows linearly with $N$. The measured
proof sizes of \cref{sec:eval} are for this capped configuration and should be read as concrete
measurements, not as an instance of the asymptotic bound.

\section{Post-Quantum Security Accounting}\label{sec:security}

The non-interactive argument is the Fiat--Shamir transform of a public-coin interactive protocol
whose oracles are Merkle-committed codewords. Its security against classical and quantum
adversaries therefore follows from a bound on the round-by-round soundness error of the
interactive protocol~\cite{bcs16,cms19} together with the collision resistance of the hash
function. This section bounds every round and derives the parameters.

\emph{Why a cubic extension.} Over the quadratic extension of the Goldilocks field ($|\K|\approx2^{128}$), as in the
square-root baseline of \cref{sec:eval}, the lookup compression and LogUp rounds have errors up to $2^{-91}$
and $2^{-100}$, and a sumcheck round $7/|\K|\approx2^{-125}$; since the quantum Fiat--Shamir bound is quadratic in the
number $t$ of queries, $2^{-91}$ leaves an adversary with $t=2^{46}$ queries a constant success probability. We
therefore draw every challenge from $\K=\Fp[w]/(w^3-7)$, $|\K|\approx2^{192}$; committed tables stay over $\Fp$, and
$\K$-valued helper tables are committed as three base tables.

\subsection{Round-by-Round Soundness}\label{sec:rbr}
Round-by-round soundness~\cite{cms19} requires a \emph{state function} on partial transcripts such that
every initial transcript of a false statement is doomed, every full doomed transcript is rejected, and
from every doomed partial transcript, for every next prover message, the next verifier challenge leads
to a non-doomed transcript with probability at most $\varepsilon_{\mathrm{rbr}}$; the doomed set must not contain
historical conditions that survive an accepting continuation~\cite{bt24}. Our doomed set is defined at every
message boundary from three objects. \emph{Per-phase decodings:} the groups opened in phase $\phi$ form a stack
$S_\phi$ that is decoded on its own when jointly $\delta$-close. \emph{An obligation:} the remaining relation (the
uncommitted tensors can complete a correct forward pass with the decoded tables) together with the pending
claims (the current sumcheck claim, the claimed evaluations not yet opened, the mask evaluations not yet
checked against the pool, the LogUp identity, and the current reduced claim of an opening), where a challenge
\emph{replaces} the claims it consumes by the reduced one. \emph{A folding potential} $\Phi_i$: the largest fraction of
query points at which the current folded word agrees with one codeword and all earlier consistency checks
pass, as in the round-by-round analyses of FRI~\cite{bgktz23,bt24}. A transcript is \emph{doomed} if (A) a
committed group or complete stack $S_\phi$ whose opening has not reached $\zeta$, or the pair $(U^\star,Z)$ of an
opening between $\zeta$ and $\theta$, is jointly $\delta$-far (the source stack is retired at $\zeta$);
(B) not (A), and the obligation is false; or (C) inside a folding protocol, $\Phi_i<1-\delta$, or $\Phi_i\ge1-\delta$ and
the unique agreeing codeword is inconsistent with the folding claim. Every complete doomed transcript
is rejected, because an accepting run checks every pending claim, every folding step and every query chain.

\begin{theorem}\label{thm:rbr}
With this state function, every verifier challenge of the argument has the error listed in
\cref{tab:rbr}; hence $\Pi$ has round-by-round soundness error at most the maximum of the table, which is
$(5/8)^{189}<2^{-128.15}$.
\end{theorem}

The proof (\cref{sec:sup-rbr}) goes through the challenges in order: (A) is left only at $\zeta$ (affine-space
theorem) and $\theta$ (line theorem); in (B) every challenge is a root of a non-zero polynomial of the listed
degree; in (C) each folding challenge errs with probability $(w+2)/|\K|$ by weighted correlated agreement
(\cref{sec:sup-fold}), and the $Q$ query positions form one challenge with error $(1-\delta)^Q$.

\begin{table}[t]
\centering\footnotesize\setlength{\tabcolsep}{2pt}
\caption{Error of every kind of verifier challenge ($|\K|=p^3>2^{191.99}$). The bounds are rounded up.}\label{tab:rbr}
\begin{tabular}{@{}p{4.25cm}ll@{}}
\toprule
challenge & error & bound\\
\midrule
sumcheck round (masked, degree $7$) & $7/|\K|$ & $2^{-189}$\\
masking coefficient $\rho\ne0$ (after $\Gamma$) & $1/(|\K|-1)$ & $2^{-191}$\\
batching challenge, degree $<2^{10}$ & $2^{10}/|\K|$ & $2^{-181}$\\
lookup compression, $T<2^{17}$, width $\le7$ & $7T/|\K|$ & $2^{-172}$\\
LogUp challenge $\xi$, $N<2^{28}$ & $(N+T)/|\K|$ & $2^{-163}$\\
mask coefficient $\lambda'$, $n_g<2^{3}$ groups & $n_g/(|\K|-p)$ & $2^{-188}$\\
proximity coefficients $\zeta$, $w\le2^{22}$ & $(w+1)/|\K|$ & $2^{-169}$\\
line coefficient $\theta\ne0$ & $w/(|\K|-1)$ & $2^{-169}$\\
folding round & $(w+2)/|\K|$ & $2^{-169}$\\
query vector, $Q=189$, $\delta=3/8$ & $(1-\delta)^Q$ & $2^{-128.15}$\\
mask-pool line and $250$ queries, $w_{\mathrm{pool}}\le2^{15}$ & $0.634^{250}+2^{15}/|\K|$ & $2^{-164}$\\
\bottomrule
\end{tabular}
\end{table}

The mask pool of each phase is committed with a separate Ligero-type hiding commitment: six rows over $\Fp$
of length $c_{\mathrm{pool}}\le2^{13}$, $256$ random extension symbols, a Reed--Solomon code of length $w_{\mathrm{pool}}\le2^{15}$ and
rate below $0.266$, and $250$ queries; its single opened combination $U+\rho'd$ is a line in the sense
of~\cite{bciks20}, and we use the proximity parameter $0.366$, below half its relative distance, which gives
the last row (full protocol and dimensions in \cref{sec:sup-lookup}). The per-phase quantities $n_g$, $C$, $E$, $K$, $n$ and $r$ of
\cref{thm:sound} are bounded for every phase of our plan by the values in the table.

\emph{Parameter derivation.} The code $\RS[w,2c]$ has rate $1/4$ and unique-decoding radius $3/8$, which
gives $Q=\lceil128/\log_2(8/5)\rceil=189$ (exponent $128.16$); the opened column positions number at most $2Q=378$,
below the $e=512$ random extension symbols that make the opened columns uniform (\cref{thm:hide}), and
$c\ge2^{10}\ge e$ in every phase. A higher rate would shorten the codewords but require more queries (rate
$1/2$ needs $Q=309$), and the list-decoding regime would reduce $Q$ at the price of proximity-gap errors
near $2^{-112}$ for our code lengths~\cite{bciks20}. The challenge field is the smallest extension of the
Goldilocks field for which every row of \cref{tab:rbr} is below $2^{-128}$.

\emph{Challenge sampling.} Challenges are derived from a keyed BLAKE3 transcript that absorbs the statement and
every prover message in a fixed encoding. A base-field challenge is a counter-indexed 64-bit output resampled
until it is below $p$, hence exactly uniform when the hash is a random oracle; a challenge in $\K$ is three of
them, and $\K\setminus\{0\}$, $\K\setminus\Fp$ are obtained by resampling. A query index in $[n]$ is a base-field challenge
resampled until it is below $n\lfloor p/n\rfloor$ and reduced modulo $n$. The bounds of \cref{tab:rbr} therefore need no
correction for sampling bias.

\subsection{Security of the Non-Interactive Argument}
\begin{theorem}\label{thm:pq}
Let $\Pi_{\mathrm{FS}}$ be the BCS transform of $\Pi$ with a hash function of output length $\lambda_h=256$
modelled as a random oracle, and let $\varepsilon_{\mathrm{rbr}}<2^{-128.15}$ be the bound of \cref{thm:rbr}.
There are absolute constants $C_1,C_2$ such that, for an adversary making $t$ oracle queries and
$t_{\mathrm{eff}}=t+O(q_V\log L)$, where $q_V$ is the number of verifier queries and $L$ the proof length,
the soundness error of $\Pi_{\mathrm{FS}}$ is at most $C_1t_{\mathrm{eff}}\varepsilon_{\mathrm{rbr}}+C_2t_{\mathrm{eff}}^22^{-256}$
classically~\cite{bcs16} and $C_1t_{\mathrm{eff}}^2\varepsilon_{\mathrm{rbr}}+C_2t_{\mathrm{eff}}^32^{-256}$ in the quantum
random-oracle model~\cite{cms19}.
\end{theorem}
\begin{proof}
$\Pi$ is cast as a public-coin interactive oracle proof: every group matrix and every folded codeword is
an oracle sent in the round in which its Merkle root is absorbed, the delayed openings of carried groups
are oracle queries made in a later round, the first oracle of each folding protocol is a fixed linear
combination of authenticated group oracles determined before its first query, and every other prover
message is sent in the clear. \Cref{thm:rbr} gives its round-by-round soundness, and the two bounds are
those of~\cite{bcs16} and of Theorem~8.6 of~\cite{cms19} for the BCS transform of such an oracle proof.
\end{proof}

We do not evaluate $C_1,C_2$; hence $128$ and $64$ bits are \emph{nominal} classical and quantum query
exponents: with the first term dominant, a success probability $\alpha$ requires
$t_{\mathrm{eff}}\gtrsim\alpha/C_1\cdot2^{128}$ classically and $t_{\mathrm{eff}}\gtrsim\sqrt{\alpha/C_1}\cdot2^{64}$ quantumly.
The quantum exponent is comparable to the query cost of Grover search on a 128-bit key~\cite{grover96},
but we do not claim equivalence with NIST security category~1~\cite{nistpqc16}, which is defined by concrete
gate and depth costs that this analysis does not model. The collision resistance of the Merkle trees is
not the bottleneck: generic collision search costs $2^{128}$ classically and $2^{85}$ quantumly~\cite{bht98} for
256-bit outputs. We do not use proof-of-work grinding.

\subsection{Zero Knowledge}\label{sec:zk}
The commitment replaces every opening of the argument, and its zero-knowledge property must be
re-established for the complete transcript. A view of the honest verifier consists of its coins, the
Merkle roots, the masked sumcheck messages, the revealed evaluations (claim values, factors of product
checks, the $y_e$ of stage~2, the mask values $\mu_g$ and $z$), the folding messages and the opened columns,
folded values and authentication paths.

\begin{lemma}[Oracle simulation]\label{lem:leaf}
Let the simulator sample the digest of every unopened leaf of a group or pool tree uniformly and
compute the inner nodes with the oracle. Call \emph{hidden} the first block $B_1$ and the chain inputs
$h_{j-1}\|H(B_j)$ of every unopened group leaf and the input of every unopened pool leaf (inner nodes, opened
leaves and folded layers are not hidden). Let $G$ be the event that in the honest prover's and verifier's
evaluations every hidden input occurs once and differs from every other input, distinct inputs give
distinct outputs, and no query of the distinguisher (also those it makes to run the verifier) is hidden.
The real and simulated experiments are identical on $G$, and for $t\le2^{64}$ queries
\begin{multline*}
\Pr[\neg G]\le\varepsilon_{\mathrm{RO}}:=2t\,(N_Lp^{-8}+N_C2^{-256}+N_Pp^{-3})\\+N_H^2(p^{-6}+2^{-256}),
\end{multline*}
where $N_L$, $N_C$, $N_P$ count the unopened group leaves, their chain inputs and the unopened pool leaves,
and $N_H$ the honest prover's and verifier's hash evaluations.
\end{lemma}

Its proof (\cref{sec:sup-zk}) shows that $B_1$ and a pool leaf have min-entropy $8\log_2p$ and $3\log_2p$ given the
view; \cref{sec:sup-hide} proves \cref{thm:zk,thm:hide,lem:onto}.

\begin{theorem}\label{thm:zk}
Assume $\mathsf H(\varepsilon_{\mathsf H})$ (\cref{def:hyp}) for the argument with the openings of \cref{sec:open},
$2Q+2\le e$ and $c\ge e$. Then $\Pi$, with the hash function as a random oracle, is statistical
honest-verifier zero knowledge against distinguishers making at most $t$ oracle queries, with error
$\varepsilon_{\mathrm{zk}}\le\varepsilon_{\mathsf H}+\varepsilon_{\mathrm{RO}}+n_{\mathrm{ph}}/|\K|$, where $n_{\mathrm{ph}}$ is the number of phases.
\end{theorem}

The theorem is conditional on $\mathsf H$, which we have not proved for the complete schedule; the
complete system is therefore zero knowledge \emph{under} $\mathsf H$, while the commitment, the opening and the
oracle simulation are proved without further assumptions. For $\Pi_{\mathrm{FS}}$, the simulator additionally
programs the challenges, as in the zero-knowledge part of~\cite{bcs16}. We make no zero-knowledge claim
against quantum or malicious verifiers.

\section{Implementation}\label{sec:impl}

The prover and verifier are written in Rust (about $2{,}900$ lines for the field, the transforms,
both commitments, the sumchecks and the model argument) and use BLAKE3 for the Merkle trees and the
Fiat--Shamir transcript and Rayon for parallelism. A Python reference implementation of the canonical
forward pass exports the parameters and every tensor of the witness in their limb-and-bucket
encodings; the prover reads these files, and the verifier reads only the plan, the prompt, the public
logits and the proof. The engineering problem is memory: the complete model commits to
\vCommitted{} base-field elements, a block phase alone to about $2.9\cdot10^{8}$, and the machine has
seven gigabytes.

\emph{Field arithmetic.} Elements of $\Fp$ are 64-bit words with the usual Goldilocks reduction.
Elements of $\K=\Fp[w]/(w^3-7)$ are triples; a product costs nine base multiplications and two
multiplications by $7$, and an inverse is computed through the norm, using the Frobenius map
$w\mapsto\zeta w$ to form the conjugates. Sumcheck tables that hold committed data stay in $\Fp$
until their first variable is bound (\emph{lazy lifting}), which halves the memory of the first round,
the most expensive one.

\emph{Groups and row length.} The tensors produced in a phase form one group per phase in which
they are opened (most are opened in the same phase; the output of a block is opened in the next),
together with the lookup multiplicities; the helper tables committed after the lookup challenges form
a second group, and every chunk of the vocabulary forms its own group, which is committed during the
embedding phase, dropped from memory, and recomputed when the chunk is used. The row length of the
groups opened in a phase is the smallest power of two that gives at most about $256$ rows, capped at
$2^{19}$; the cap is set by the stage-2 tables, two vectors of $c$ elements of $\K$ per combination
$U_e$, and by the folding protocol, which holds the message and codeword of $U^\star$ over $\K$. Tables
smaller than a row (biases, LayerNorm parameters, row statistics, lookup multiplicities) are packed
in decreasing order of size into shared rows instead of occupying one row each.

\emph{Encoding.} Rows are encoded by eight transforms of length $c$ on the cosets of $\langle\omega^8\rangle$
(decimation in frequency, contiguous per-stage twiddles), and the bit-reversed output order is
kept: it places the evaluations at $x$ and $-x$ next to each other, and a Merkle leaf reads two
adjacent words per row. This made row encoding $2.3$ times faster than a single transform of length
$8c$ in natural order. Encodings are never stored. Leaves are hashed while streaming over batches of
eight rows, with a chained hash per leaf, and the opened columns are recomputed during the opening by
encoding every row a second time; this doubles the encoding work but keeps the memory of a commitment
at the size of its data plus one batch of codewords.

\emph{Opening and verifier.} Stage 3 forms $U^\star$ and the proximity combination $Z$ in one pass over all
rows of all groups, then folds $W$ and its codeword in place, committing each folded codeword with a
Merkle tree over pairs; query positions are deduplicated and multiproofs share internal nodes. The
verifier replays the transcript, evaluates the public tables and the $\eq$-weights of all claim points
itself, combines the opened columns of all groups into the first oracle at every query, checks every
fold and authenticates all leaves.

\emph{Memory.} Together with streaming the vocabulary, merging the stage-2 combinations of packed rows
and lazy lifting, these choices reduced the peak memory of the largest phase from more than the
available seven gigabytes to \vNewPeak{}. In a block phase the peak occurs during the protocol steps,
when the witness tables of the phase and the sumcheck tables of the largest step coexist; the
commitment itself never holds more than one batch of codewords.

\section{Evaluation}\label{sec:eval}

\emph{Setup.} All measurements use one virtual machine with two cores and seven gigabytes of memory,
GPT-2 small~\cite{gpt2} with its released weights, and the 16-token prompt ``The capital of France is
Paris. The capital of Germany is Berlin, and the''. The statement reveals the prompt and the
$50{,}257$ logits of the last position. Times are wall-clock, proof sizes are the sizes of the proof
files, and verification runs in a separate process that reads only public files. \Cref{tab:params}
lists the parameters.

Timings vary with the load of the shared virtual machine; the baseline and the complete-model runs of
this work were therefore measured back to back, and ratios are more reliable than absolute times.

\emph{Baseline.} The baseline is the same interactive argument, on the same machine and data,
compiled with a Ligero-type hiding commitment over the quadratic extension of the Goldilocks field:
every commitment is opened separately by revealing one masked row combination and $250$ columns of a
code of rate below $0.266$. It uses the same prover code for the protocol steps, and the
comparison isolates the commitment, the opening and the field.

\begin{table}[t]
\centering\footnotesize\setlength{\tabcolsep}{3pt}
\caption{Parameters of the implementation.}\label{tab:params}
\begin{tabular}{@{}lll@{}}
\toprule
parameter & this work & baseline\\
\midrule
base field $\Fp$ & $2^{64}-2^{32}+1$ & same\\
challenge field & cubic, $2^{192}$ & quadratic, $2^{128}$\\
code & $\RS[8c,2c]$, rate $1/4$ & rate $<0.266$\\
queries $Q$ & $189$ per phase & $250$ per commitment\\
extension symbols $e$ & $512$ per row & $256$ per row\\
row length $c$ & $\le2^{19}$ ($\approx256$ rows) & per commitment\\
hash & BLAKE3, 256 bits & same\\
round-by-round error & $<2^{-128}$ & $2^{-91}$\\
\bottomrule
\end{tabular}
\end{table}

\subsection{Proof Size, Time and Their Breakdown}\label{sec:ev-main}\label{sec:ev-break}

\begin{table}[t]
\centering\footnotesize\setlength{\tabcolsep}{2.6pt}
\caption{Complete GPT-2 forward pass, 16 tokens, two cores.}\label{tab:main}
\begin{tabular}{@{}lrrrr@{}}
\toprule
 & \multicolumn{2}{c}{1 block} & \multicolumn{2}{c}{12 blocks}\\
\cmidrule(lr){2-3}\cmidrule(l){4-5}
 & baseline & this work & baseline & this work\\
\midrule
proof size & \vOldProofA{} & \vNewProofA{} & \vOldProof{} & \vNewProof{}\\
verification (s) & \vOldVerifyA{} & \vNewVerifyA{} & \vOldVerify{} & \vNewVerify{}\\
prover (s) & \vOldProveA{} & \vNewProveA{} & \vOldProve{} & \vNewProve{}\\
peak memory & \vOldPeakA{} & \vNewPeakA{} & \vOldPeak{} & \vNewPeak{}\\
round-by-round error & $2^{-91}$ & $2^{-128}$ & $2^{-91}$ & $2^{-128}$\\
\bottomrule
\end{tabular}
\end{table}

\Cref{tab:main} gives the main result. For the complete model the proof shrinks by a factor of
\vShrink{} and verification becomes \vVerSpeed{} times faster. The one-block configuration (the
embedding, one block, the final LayerNorm and the full vocabulary) shows the same picture with a
factor of \vShrinkA{} in proof size and \vVerSpeedA{} in verification time. The prover is \vSlow{} times slower: every
row is encoded twice at a code length about twice that of the baseline, all challenge arithmetic is in
a field of three base elements instead of two, and the opening adds two sumchecks over every committed
table. The round-by-round error of the baseline is that of its lookup-compression rounds over the
quadratic field; a union bound over all rounds of the baseline gives $2^{-85}$. Both configurations
compute the same logits, and at the public last position the predicted token is the same as for
binary64 inference.

\begin{table}[t]
\centering\footnotesize\setlength{\tabcolsep}{2.4pt}
\caption{Proof size by phase (KiB) and its composition in this work. Block and chunk rows are means;
``rows'' is the number of committed rows opened in the phase.}\label{tab:phase}
\begin{tabular}{@{}lrrrrrrr@{}}
\toprule
 & base- & total & rows & columns & column & folded & other\\
phase & line & & & & paths & layers & \\
\midrule
\vPhaseRows
\bottomrule
\end{tabular}
\end{table}

\emph{Where proof size and time go.} \Cref{tab:phase} breaks the proof down. In a block phase the opened columns dominate: \vBlockRows{}
rows of $2^{19}$ elements are opened at $189$ positions, at $16$ bytes per row and position. The folded
layers with their multiproofs, the part that grows with $\log^2c$, take about a fifth of the proof,
and the remaining transcript (sumcheck messages, revealed values and the mask pool) about a fifth. The
phases of the vocabulary chunks and the final LayerNorm have less data, but their groups still have a
few hundred rows (the final LayerNorm opens the carried output of the last block), and they pay the
folding protocol in full. Across the complete model, \vQlin{}\% of the proof depends on the number of queries (columns, paths
and folded values), and the rest is independent of it.

\begin{table}[t]
\centering\footnotesize\setlength{\tabcolsep}{2.4pt}
\caption{Prover time by phase (seconds; block and chunk rows are means over the 12 blocks and 7
chunks of the complete model).}\label{tab:time}
\begin{tabular}{@{}lrrrrrrrr@{}}
\toprule
 & \multicolumn{4}{c}{baseline} & \multicolumn{4}{c}{this work}\\
\cmidrule(lr){2-5}\cmidrule(l){6-9}
phase & com. & prot. & open & total & com. & prot. & open & total\\
\midrule
\vTimeRows
\bottomrule
\end{tabular}
\end{table}

\Cref{tab:time} splits the prover time of every phase. The embedding phase is dominated by the
commitment to the whole vocabulary, which a reused parameter commitment would avoid; in a block phase each
part is $2.2$ to $2.6$ times slower than in the baseline, the protocol part because of the cubic field alone.

\subsection{The Commitment, Scaling and Security Level}\label{sec:ev-pcs}\label{sec:ev-scale}

\begin{figure}[t]
\centering
\includegraphics[width=\columnwidth]{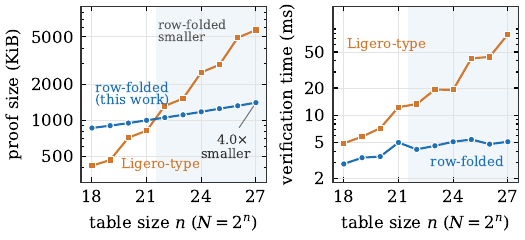}
\caption{One table of $2^{n}$ base-field elements, committed and opened at one point by the
row-folded commitment and by the Ligero-type commitment of the baseline (cubic field,
two cores). Left: proof size; right: verification time. Log scale; shaded: row-folded is smaller.}\label{fig:pcs}
\end{figure}

\emph{The commitment in isolation.} To isolate the commitment, we commit to one random table of $N=2^n$
base-field elements, $n=\vPcsLo$ to $\vPcsHi$, and prove its evaluation at one random point with both
commitments (\cref{fig:pcs}). The row-folded commitment uses $c=2^{\min(n-8,19)}$, hence about $256$ rows
until the cap; the Ligero-type commitment chooses the row length that minimises its proof size.
The Ligero-type proof grows with $\sqrt{N}$, from \vPcsLigLo{} to \vPcsLigHi{}. The row-folded proof
has a larger constant, the $189$ queries into the folded layers, but grows only with $\log^2N$ while
the number of rows is constant, from \vPcsFoldLo{} to \vPcsFoldMid{}; it is smaller from $n=\vPcsCross$
on, and at $n=\vPcsHi$ it is \vPcsRatio{} times smaller. Verification of the row-folded opening takes
$3$ to $5$ milliseconds at every size, while that of the Ligero-type opening grows from $5$ to $78$
milliseconds. Commitment time is $1.3$ to $2$ times that of the Ligero-type commitment for tables of
$2^{19}$ elements and more, as expected from the longer code. The committed tables of the
argument are far beyond the crossover: a block phase commits about $2^{28}$ elements in one opening.

\begin{table}[t]
\centering\footnotesize\setlength{\tabcolsep}{3pt}
\caption{Effect of the maximal row length $c_{\max}$ on the one-block configuration.}\label{tab:cl}
\begin{tabular}{@{}lrrr@{}}
\toprule
 & $c_{\max}=2^{17}$ & $2^{18}$ & $2^{19}$\\
\midrule
rows opened in the block phase & \vClRowsA & \vClRowsB & \vClRowsC\\
proof size (MiB) & \vClProofA & \vClProofB & \vClProofC\\
verification (s) & \vClVerA & \vClVerB & \vClVerC\\
prover (s) & \vClProveA & \vClProveB & \vClProveC\\
peak memory (GiB) & \vClPeakA & \vClPeakB & \vClPeakC\\
\bottomrule
\end{tabular}
\end{table}

\emph{Row length.} The row length trades memory for proof size (\cref{tab:cl}). Each halving of
$c_{\max}$ doubles the number of rows opened in the block phase and hence its column part, and the
proof grows from \vClProofC{} to \vClProofB{} and \vClProofA{}~MiB, while the peak memory falls from
\vClPeakC{} to \vClPeakA{}~GiB, because the stage-2 tables and the folding protocol hold vectors of
length $c$ over $\K$. Prover and verification times differ by less than a fifth between the three settings, since the
total encoding work is the same; the differences are within the variation of the shared machine. On a machine with more memory, $c_{\max}=2^{20}$ or $2^{21}$ would continue the trend.

\begin{figure}[t]
\centering
\includegraphics[width=\columnwidth]{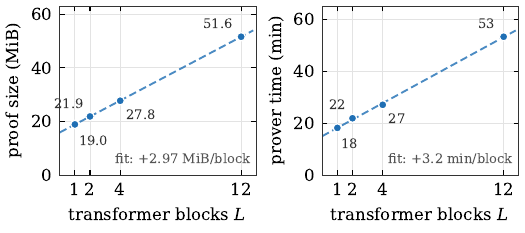}
\caption{Proof size and prover time against the number of transformer blocks (embedding, $L$ blocks,
final LayerNorm, full vocabulary; two cores); dashed: linear fits.}\label{fig:depth}
\end{figure}

\emph{Depth.} \Cref{fig:depth} shows the configurations with $1$, $2$, $4$ and $12$ blocks. Proof
size and verification time grow linearly with the number of blocks, by \vPerBlock{} and
\vPerBlockVer{} seconds per block, on top of a fixed part for the embedding, the final LayerNorm and the
vocabulary of \vFixedProof{} and \vFixedVer{} seconds. Prover time grows by about \vPerBlockProve{}
seconds per block (least-squares fit; the increments between our runs range from $156$ to $223$
seconds per block) on a fixed part of about \vFixedProve{} seconds. A model of the same width with $48$ blocks would therefore have a proof of about
\vExtrapProof{}. Peak memory does not grow with depth, since the phases are proved one after another
and only the output of the previous block is carried.

\begin{table}[t]
\centering\footnotesize\setlength{\tabcolsep}{2.2pt}
\caption{Estimated proof size of the complete model for other code parameters (nominal security
exponents; $^\ast$see text).}\label{tab:tradeoff}
\begin{tabular}{@{}lrrrr@{}}
\toprule
configuration & $Q$ & class. & quant. & proof\\
\midrule
\vTradeRows
\bottomrule
\end{tabular}
\end{table}

\emph{Security level.} \Cref{tab:tradeoff} gives engineering estimates for other parameters, from the
measured split between the query-dependent and the fixed part of the proof (paths scaled by tree depth).
The grinding row puts a 20-bit work nonce on the query challenge (quantum exponent $64$, or $54$ if
grinding is credited nothing). Grinding and list decoding would save about \vTradeGrind{}\% and
\vTradeList{}\%, but their quantum security is not analysed and list decoding has proximity errors near
$2^{-112}$; rate $1/8$ saves about \vTradeEight{}\% at the same nominal level, at twice the encoding work and
codeword memory.

\subsection{Attacks and Comparison}\label{sec:ev-attack}\label{sec:ev-compare}

\begin{table}[t]
\centering\footnotesize\setlength{\tabcolsep}{2.4pt}
\caption{Attacks; all are rejected. Tampering changes one element of one kind in a valid proof of the
complete model (12 blocks); the cheating prover runs on the one-block configuration. The last column
names the first check that fails.}\label{tab:attacks}
\begin{tabular}{@{}p{4.3cm}<{\strut}rl@{}}
\toprule
attack & count & first failing check\\
\midrule
sumcheck messages, mask sums, claimed values & \vAtkStream{} & sumcheck, gadget, masks\\
\specialrule{0.2pt}{0pt}{0pt}
group roots & \vAtkRoot{} & sumcheck\\
\specialrule{0.2pt}{0pt}{0pt}
mask-pool roots and pool openings & \vAtkPool{} & mask evaluations\\
\specialrule{0.2pt}{0pt}{0pt}
mask values $\mu_g$ / proximity value $z$ & \vAtkMu{} / \vAtkZv{} & batched opening\\
\specialrule{0.2pt}{0pt}{0pt}
folding rounds / folded roots & \vAtkRound{} / \vAtkLroot{} & batched opening\\
\specialrule{0.2pt}{0pt}{0pt}
final message / opened columns & \vAtkFin{} / \vAtkCol{} & batched opening\\
\specialrule{0.2pt}{0pt}{0pt}
column / folded multiproofs & \vAtkGpath{} / \vAtkLpath{} & batched opening\\
\specialrule{0.2pt}{0pt}{0pt}
folded values & \vAtkLval{} & batched opening\\
\specialrule{0.2pt}{0pt}{0pt}
one wrong entry, rest proved honestly & \vBump{} & sumcheck of that phase\\
\specialrule{0.2pt}{0pt}{0pt}
one wrong entry, downstream recomputed & \vCons{} & sumcheck of that phase\\
\bottomrule
\end{tabular}
\end{table}

We attacked the verifier in two ways (\cref{tab:attacks}). \emph{Tampering} changes one element of a
valid proof: a sumcheck message, a mask sum or evaluation, a claimed or revealed evaluation, a group or
pool root, the pool opening, a mask value, the proximity value $z$, an evaluation round, a folded root, the final message, an
opened column, a column multiproof, a folded value or a folded multiproof. The verifier rejected all
\vTamperA{} tampered proofs of the one-block configuration and all \vTamperB{} of the complete model. A
\emph{cheating prover}, run on the one-block configuration, changes one entry of one computed tensor
and proves the rest honestly
(\vBump{} runs, one per kind of tensor), or recomputes the whole downstream computation, including the
public logits, from the wrong entry (\vCons{} runs), which is the attack that the chaining of
tensors across layers and phases must stop. All \vCheat{} cheating runs were rejected in the phase in
which the wrong entry was introduced.

\begin{table}[t]
\centering\footnotesize\setlength{\tabcolsep}{2pt}
\caption{Published proofs of language-model inference. Times are on different hardware and for
different relations; PQ: soundness analysed against quantum adversaries.}\label{tab:compare}
\begin{tabular}{@{}llllc@{}}
\toprule
system & relation & model & proof, time & PQ\\
\midrule
zkLLM~\cite{zkllm24} & integer & Llama-2 13B & $<200$~kB, 803~s, A100 & no\\
ZIP~\cite{zip25} & FP per op. & 11M params & 34.5~h, 48 cores & no\\
baseline & FP, CR & GPT-2 124M & \vOldProof{}, \vOldProveMin{}~min, 2 cores & no\\
this work & FP, CR & GPT-2 124M & \vNewProof{}, \vNewProveMin{}~min, 2 cores & yes\\
\bottomrule
\end{tabular}
\end{table}

\Cref{tab:compare} places the result among published systems; the comparison is across relations and
hardware and only indicates orders of magnitude. Integer provers for language models report much
smaller proofs, for example below $200$~kB for a 13-billion-parameter model in zkLLM~\cite{zkllm24},
because they use elliptic-curve commitments with constant-size openings; a quantum computer breaks
these, and the proven relation is a quantized stand-in for the served model. The only other system
that we know of that proves floating-point linear layers, ZIP~\cite{zip25}, reports $34.5$ hours on
$48$ cores for an 11-million-parameter model, because it pays for every floating-point operation. To
our knowledge the present argument is the first that proves the floating-point semantics of a complete
language model with a succinct proof, and the first proof of a complete language model whose soundness
is analysed against quantum adversaries. Its remaining overhead is concentrated in the opened columns
and could be removed by a second level of folding over the column dimension, in the manner of
code-switching~\cite{orion22,blaze25}, or by recursion.

\section{Related Work}\label{sec:related}

\emph{Zero-knowledge proofs of machine-learning inference.} Early systems proved convolutional
networks with sumcheck-based arguments~\cite{zkcnn21} or with conversions between arithmetic and
Boolean representations~\cite{mystique21}; a survey is~\cite{peng25}. Systems for language models
prove fixed-point or integer approximations of the model: zkLLM~\cite{zkllm24} with a parallel lookup
argument and a specialised attention proof, zkGPT~\cite{zkgpt25}, OpenLLM~\cite{openllm26},
DeepProve~\cite{deepprove26}, Jolt Atlas~\cite{joltatlas26} and NanoZK~\cite{nanozk26}, most with
elliptic-curve or pairing-based commitments. Their proofs can be very small, but the proven relation
is a quantized stand-in for the served model, and their soundness does not survive a quantum
adversary. Sampling-based verification~\cite{anchuri26} and trusted hardware~\cite{veriattn26} trade
soundness or trust for speed, and bit-exact re-execution~\cite{cankaya26} shows how much
device-specific detail a relation must fix if it is to describe a native kernel exactly.

\emph{Floating-point arithmetic in zero knowledge.} Garg et al.~\cite{garg22} prove floating-point
computations up to a relative error bound, Ernstberger et al.~\cite{ernstberger24} give
IEEE-754-compliant circuits at $64$ constraints per single-precision multiplication, and
ZIP~\cite{zip25} reuses such circuits for the linear layers of a network; the cost of all three grows
with the number of floating-point operations. The correctly rounded relation that we compile replaces
the operations of a dot product by one exact integer identity and one rounding per output, with a cost
independent of the inner dimension~\cite{zms26}; its first compilation used a square-root-size
commitment, which is the baseline of \cref{sec:eval}. Error-bounded relations leave slack that an adversary can use to change generated
tokens~\cite{zms26}.

\emph{Hash-based multilinear commitments.} Ligero~\cite{ligero17} and Brakedown~\cite{brakedown23}
commit to a matrix of codewords and open row combinations, with proofs of size proportional to the
square root of the data; Orion~\cite{orion22} and Blaze~\cite{blaze25} reduce this by proof
composition or code switching. FRI~\cite{fri18,deepfri20} and its multilinear adaptations
BaseFold~\cite{basefold24}, FRI-Binius~\cite{binius23,dp24} and WHIR~\cite{whir25} give polylogarithmic
proofs for a single polynomial, with proximity analyses based on the correlated-agreement results
of~\cite{bciks20}. Our commitment combines the row layout of the first family with the folding opening
of the second and adds what a large zero-knowledge argument needs:
packing of thousands of small tables, a two-stage reduction of all claims of a phase to one
combination, and hiding by row extensions and a masking row over the extension field.

\emph{Zero-knowledge sumchecks and masking.} Masked sumchecks go back to~\cite{cfs17} and were made
practical by Libra~\cite{libra19}; Virgo~\cite{virgo20} and Aurora~\cite{aurora19} hide FRI-based openings with
masking polynomials. Here the first folding oracle is never committed; masking rows over $\K$ and row
extensions suffice.

\emph{Post-quantum succinct arguments.} The classical security of the BCS transform was established
in~\cite{bcs16}, and Chiesa, Manohar and Spooner~\cite{cms19} proved it in the quantum random-oracle
model for interactive oracle proofs with round-by-round soundness. Lattice-based commitments and
folding schemes~\cite{greyhound24,latticefold24,symphony25,protogalattice26} are an alternative
post-quantum route with smaller proofs for some workloads, under structured-lattice assumptions. Deployed hash-based systems often state classical security with
grinding; we size every round for the quantum bound instead.

\section{Discussion and Limitations}\label{sec:discussion}

\begin{table}[t]
\centering\footnotesize\setlength{\tabcolsep}{2pt}\renewcommand{\arraystretch}{1.05}
\caption{Limitations of the result.}\label{tab:limits}
\begin{tabular}{@{}>{\raggedright\arraybackslash}p{2.0cm}<{\strut}>{\raggedright\arraybackslash}p{3.1cm}<{\strut}>{\raggedright\arraybackslash}p{3.3cm}<{\strut}@{}}
\toprule
limitation & consequence & possible remedy\\
\midrule
masking condition $\mathsf H$ not proved for the full schedule & zero knowledge of the complete argument is conditional (\cref{thm:zk}) & fresh pads for every revealed value, or a joint-rank certificate over the whole reveal schedule\\
\specialrule{0.2pt}{0pt}{0pt}
compiler constants $C_1,C_2$ not evaluated & 128/64 bits are nominal query exponents & concrete Fiat--Shamir bounds for the BCS transform\\
\specialrule{0.2pt}{0pt}{0pt}
honest verifier, classical distinguishers & no zero-knowledge claim against quantum or malicious verifiers & programmed challenges and a quantum simulation argument\\
\specialrule{0.2pt}{0pt}{0pt}
parameters committed afresh per proof & proves that \emph{some} parameters give $y$, not a published model & equality argument with a published commitment; reusing a hiding commitment needs fresh randomization ($2Q<e$ protects one opening)\\
\specialrule{0.2pt}{0pt}{0pt}
padded parameters unconstrained & relation of the widened network & public mask and one zero-check\\
\specialrule{0.2pt}{0pt}{0pt}
windowed formats, published unary tables & full \bfs{} range and exact real functions not covered & wider windows; tables are part of the statement by design\\
\specialrule{0.2pt}{0pt}{0pt}
memory cap $c\le2^{19}$, one machine & column part grows linearly in the largest phases; times on other machines extrapolated & larger memory, a second folding level, or one batched opening\\
\bottomrule
\end{tabular}
\end{table}

\emph{Where the bytes go, and how to remove them.} Of the three parts of a block-phase proof
(\cref{tab:phase}), opened columns ($16QR$ bytes), the folding protocol ($O(Q\ell^2)$ hashes) and the step
transcript, only the first is not polylogarithmic, because memory caps the row length. A second folding
level over the columns~\cite{orion22,blaze25}, one batched opening for all phases, or more memory
(\cref{tab:cl}) would reduce it; each would need the analysis of \cref{sec:pcs,sec:security} redone.

\emph{Security level versus size.} The unique-decoding regime and the target $\varepsilon_{\mathrm{rbr}}\le2^{-128}$ fix the number
of queries, and with it most of the proof; grinding and list decoding are not analysed for the quantum
bound, and a lower rate is the safe way to shorten the proof (\cref{tab:tradeoff}).

\emph{What the verifier learns.} The statement reveals the prompt, the plan with its formats
and tables, and the last-position logits. The formats bound the magnitude of every tensor and must be fixed from
calibration data, not from the input. Proof size and row counts depend only on the plan.

\emph{Limitations.} \Cref{tab:limits} lists the limits, their consequences and possible remedies.

\section{Conclusion}\label{sec:conclusion}
A proof of the floating-point inference of a complete language model can be small, analysed against
quantum adversaries and produced on commodity hardware: \vNewProof{} and \vNewVerify{} seconds of
verification for GPT-2 small, with every challenge below $2^{-128}$ and a nominal 64-bit quantum query
exponent, from a prover that runs in \vNewPeak{} of memory on two cores; it is zero knowledge under an
explicit masking condition. The construction that makes this possible is a
commitment that lays out thousands of tables as rows of one code, reduces every claim of a phase to
one row combination, and proves that combination and the proximity of all rows by one folding proof. The open problems are the column overhead of the largest phases (a second folding level or
recursion), a proof of the masking condition, explicit compiler constants, constraints on the padded
parameters, and zero knowledge against quantum verifiers.

\bibliographystyle{IEEEtran}
\bibliography{refs}

\clearpage
\setcounter{section}{0}\setcounter{subsection}{0}\setcounter{table}{0}\setcounter{figure}{0}
\setcounter{equation}{0}\setcounter{lemma}{0}\setcounter{theorem}{0}\setcounter{definition}{0}\setcounter{remark}{0}
\renewcommand{\thesection}{S\arabic{section}}\renewcommand{\theHsection}{S\arabic{section}}
\renewcommand{\thetable}{S\arabic{table}}\renewcommand{\theHtable}{S\arabic{table}}
\renewcommand{\thefigure}{S\arabic{figure}}\renewcommand{\theHfigure}{S\arabic{figure}}
\renewcommand{\thelemma}{S\arabic{lemma}}\renewcommand{\theHlemma}{S\arabic{lemma}}
\renewcommand{\theequation}{S\arabic{equation}}\renewcommand{\theHequation}{S\arabic{equation}}
\renewcommand{\theHtheorem}{S\arabic{theorem}}\renewcommand{\theHdefinition}{S\arabic{definition}}\renewcommand{\theHremark}{S\arabic{remark}}
\twocolumn[{\begin{center}\vspace*{2pt}
{\LARGE Supplementary Material}\\[6pt]
{\large Succinct Post-Quantum Zero-Knowledge Proofs of Floating-Point Language-Model Inference}\\[4pt]
{\normalsize Hassan Khodaiemehr, Khadijeh Bagheri, and Chen Feng}\\[10pt]
\begin{minipage}{0.9\textwidth}\small\itshape This supplement contains the proofs and specifications referred to in the main
paper: the round-by-round state function and its transitions, the folding test, the complete rounding
gadget with its parameter certificate, the oracle simulation and the entropy of the Merkle leaves, the
lookup checks and the mask-pool protocol, the derivation of the efficiency bounds, and the hiding proofs. Theorems, tables and sections without the prefix S refer to the main
paper.\end{minipage}\vspace{14pt}
\end{center}}]
\section{Size of the Argument}\label{sec:sup-size}
\Cref{tab:sizes} lists the size of the interactive argument for GPT-2 small; the per-phase bounds used in
\cref{tab:rbr} ($n_g<8$ groups, batching degree below $2^{10}$, $T<2^{17}$, $N<2^{28}$) hold for every phase.

\begin{table}[h]
\centering\footnotesize\setlength{\tabcolsep}{2.5pt}
\caption{Size of the argument for GPT-2 small with a 16-token prompt.}\label{tab:sizes}
\begin{tabular}{@{}lrp{3.0cm}@{}}
\toprule
quantity & value & note\\
\midrule
phases & 21 & embedding, 12 blocks, final LN, 7 vocabulary chunks\\
committed tensors & 482 & up to 15 tables each\\
committed base-field elements & \vCommitted{} & including pads\\
Merkle-committed groups & 63 & three per phase on average\\
unary tables & 61 & published in the plan\\
largest lookup table & $<2^{17}$ rows & GELU, exponential\\
lookups per phase & $<2^{28}$ & \\
mask-pool slots per block phase & 977 & masks of all sumchecks of a phase\\
mask-pool table / code length & $2^{13}$ / $2^{15}$ & block phases; six rows, rate $<0.266$\\
\bottomrule
\end{tabular}
\end{table}

\section{Round-by-Round Soundness}\label{sec:sup-rbr}

This section proves \cref{thm:rbr}. Round-by-round soundness~\cite{cms19} asks for a set of \emph{doomed}
partial transcripts such that (i) the empty transcript of a false statement is doomed, (ii) every
\emph{complete} doomed transcript is rejected, and (iii) for every doomed partial transcript ending before a
verifier challenge, and for every prover message that precedes the challenge, the challenge leads to a
non-doomed transcript with probability at most the error listed for it in \cref{tab:rbr}. Property (ii) rules
out historical conditions: a condition that stays true after an accepting continuation (for instance
``the first folding oracle was far'') cannot be part of the definition. A counterexample of this kind, which
guided the definition below, is the odd word $f(x)=x^{2c+1}$ on $D_0$: it is $\delta$-far from
$\RS[w,2c]$, but its fold with $\sigma_1=0$ is the zero codeword, after which an honest-looking continuation is
accepted. The transcript must therefore leave the doomed set at $\sigma_1$, and it does in the definition
below, at a cost of at most $w/|\K|$ charged to that challenge.

\subsection{Objects and Claims}
\emph{Phases and stacks.} Every group is opened in exactly one phase; $S_\phi$ denotes the groups opened in
phase $\phi$, together with their masking rows. All decodings are taken per phase: if $S_\phi$ is jointly
$\delta$-close, $\hat f^{\phi}$ denotes the decoded tables of its groups. Before all groups of $S_\phi$ are
committed, a committed group $g\in S_\phi$ is decoded on its own when its rows are jointly close; once $S_\phi$ is
complete and jointly close, the two decodings coincide by uniqueness within the unique-decoding radius.
Groups of different phases are never decoded jointly.

\emph{Obligations.} At every message boundary the transcript carries an \emph{obligation}, the conjunction of
(1) the \emph{remaining relation}: there are values for the tensors not yet committed that, together with
the decoded tables of the committed groups, form a canonical forward pass on $\tau$ with output $y$ whose
steps not yet started are correct; and (2) the \emph{pending claims}: the current claim of the sumcheck in
progress; every claimed evaluation $v_{c,k,j}$ not yet consumed by its opening; every announced mask
evaluation $\gamma$ not yet consumed by the pool check; the LogUp identity of the phase before its sumcheck
starts; and, inside an opening, the current reduced claim ($s_c$, then the stage-2 claim, then $y$ and $\mu_g$,
then $y^\star$ and, after $\zeta$, $y^\star$ and $z$, then $y_W$). Each claim is evaluated with respect to the decoded
tables of its own phase and the committed mask pool, except that between $\zeta$ and $\theta$ the claims $y^\star$
and $z$ of the running opening are evaluated on the decoded pair $(\hat U^\star,\hat Z)$. The remaining relation
involves only tables read by steps not yet started, and every step that reads a table of $S_\phi$ has finished
before the opening of $\phi$; hence after $\zeta$ the obligation refers to $S_\phi$ only through $y^\star$ and $z$. When a challenge consumes claims, they are \emph{replaced} by the reduced claim; in particular
an announced mask sum $\Gamma$ is not pending after its $\rho$: the claims $H$ and $\Gamma$ are replaced by the
sumcheck claim $H+\rho\Gamma$, and $\mu_g$, $z$, $y$ are replaced by $y^\star$ and $y_W$.

\emph{Folding potential.} During the folding protocol of an opening, after challenge $\sigma_i$ ($0\le i\le\ell$,
with $i=0$ meaning ``after $\theta$''), let $G_i\subseteq D_1$ be the set of query points $y$ whose consistency checks
at layers $1,\dots,i-1$ pass (these involve only words committed up to round $i$), $F_i=\mathrm{Fold}_{\sigma_i}(\pi^{(i-1)})$ the
current folded word on $D_i$ ($F_0=\pi^{(0)}=W$), and
\[
\Phi_i=\max_{v\in C_i}\Pr_{y\in D_1}\bigl[y\in G_i\wedge F_i=v\text{ above }y\bigr],
\]
where ``$F_i=v$ above $y$'' means that $F_i$ agrees with $v$ at the point(s) of $D_i$ above $y$,
and $C_i=\RS[w/2^i,2c/2^i]$ and the agreement for $i=0$ is required at both points $\pm\sqrt y$. If $\Phi_i\ge1-\delta$,
the maximizing codeword $v_i$ is unique (two codewords of $C_i$ agree on less than a quarter of $D_i$).

\subsection{The Doomed Set}
A partial transcript is \emph{doomed} if it has been rejected, or if one of the following holds.
\begin{enumerate}[(A)]
\item Some phase $\phi$ whose opening has not yet reached the challenge $\zeta$ has a committed group that is
jointly $\delta$-far on its own, or has all its groups committed and $S_\phi$ jointly $\delta$-far; or, inside the opening
of $\phi$ after $\zeta$ and before $\theta$, the pair $(U^\star,Z)$ is jointly $\delta$-far. The condition on the source
stack $S_\phi$ is retired at $\zeta$: from then on only the pair counts for $\phi$.
\item (A) does not hold and the obligation is false.
\item Inside the folding protocol of an opening, after $\sigma_i$: $\Phi_i<1-\delta$, or $\Phi_i\ge1-\delta$ and the
evaluation functional of the message of $v_i$ differs from the current folding claim. After the final message
$(\eta_0,\eta_1)$ and before the query vector: the fraction of $y\in D_1$ that pass all $\ell$ checks is less than $1-\delta$.
\item After the query vector: some queried chain failed (the transcript is rejected).
\end{enumerate}
During an opening, (C) refers to that opening's folding; (A) and (B) continue to refer to all other phases and
to the obligation outside the opening, whose claims about $S_\phi$ have all been reduced into $y_W$.

\emph{Initial state.} No group is committed and the obligation is the statement itself, which is false; hence
the empty transcript is in state (B).

\emph{Final state.} A complete transcript has opened every phase and run every check. If it is not rejected,
every pending claim has been checked at its final point, the pool check and every folding check passed, and
every query chain passed; by the definitions, (A)--(C) are false at the end, and the transcript is not doomed.
Equivalently, every complete doomed transcript is rejected.

\subsection{Transitions}
\emph{Prover messages} never leave the doomed set: a commitment adds a group (it can create (A), and if it
completes $S_\phi$ with a close stack the decodings are unchanged); an announced value adds a pending claim or
is the input of the next challenge; a sumcheck message is followed by its challenge. In state (B) the
verifier's next check uses only the current claim, and a false current claim is either rejected immediately
(if the message does not satisfy the check) or carried to the challenge.

\emph{Challenges in state (B).} (1) A sumcheck round of degree $d\le7$: if the current claim is false and the
round message passes the check, the message differs from the true round polynomial, and the challenge is a
root of the difference with probability at most $7/|\K|$. (2) A masking coefficient $\rho\in\K\setminus\{0\}$:
$(H-\sum F)+\rho(\Gamma-\sum G)$ is a non-zero polynomial of degree $1$ when $H$ or $\Gamma$ is false: error
$1/(|\K|-1)$. (3) A batching challenge (claims, constraints, $\kappa$, $\kappa'$, the pool coefficient $\lambda$, the
first step challenge of a protocol step): a false conjunct makes the combination a non-zero polynomial of
total degree below $2^{10}$: error $2^{10}/|\K|$. This also covers the transition from a false step relation in
the remaining relation to a false first claim of that step. (4) Lookup challenges $\gamma$ and $\xi$: errors
$7T/|\K|$ and $(N+T)/|\K|$ as in \cref{sec:sup-lookup}. (5) $\lambda'\in\K\setminus\Fp$: error $n_g/(|\K|-p)$. (6) $\theta$, in
state (B) inside an opening: $y_W-\tilde{\hat W}(\beta)$ is non-zero and linear in $\theta\in\K\setminus\{0\}$: error $1/(|\K|-1)$. (7)
The pool challenge $\rho'$ and the pool query vector are treated like $\theta$ and the queries of (C), with the errors of \cref{sec:sup-lookup}.

\emph{Challenges in state (A).} The coefficients $\zeta$ form one challenge (a vector), at which the source
stack is retired. If $S_\phi$ is jointly far, $Z$ is $\delta$-far except with probability $(w+1)/|\K|$ (proof of
\cref{thm:sound}), and then $(U^\star,Z)$ is jointly far, which is (A) for the pair. The complementary event,
in which a far stack yields a close pair and the transcript may leave the doomed set, is charged to $\zeta$;
an example is two far rows $f,-f$ whose combination $Z$ vanishes when $\zeta_0=\zeta_1$. From a jointly far pair, $\theta$ makes $W$ $\delta$-far, hence $\Phi_0<1-\delta$ (agreement on a fraction
$1-\delta$ of the pairs $\pm x$ implies agreement on a fraction $1-\delta$ of the points), except with probability
$w/(|\K|-1)$ (line theorem, restricted to $\theta\ne0$); this is (C). Challenges of other phases do not change (A).
If $S_\phi$ is close, (A) does not hold for $\phi$; the pair is close with decodings $(\hat U^\star,\hat Z)$, the
combinations of the decoded tables, and a false claim $y^\star$ stays false, which is (B). After $\theta$, if
$y_W\ne\tilde{\hat W}(\beta)$ with $\hat W=\hat U^\star+\theta\hat Z$, either $\Phi_0<1-\delta$, which is (C), or the maximizing $v_0$
agrees with $W$ on a fraction $1-\delta$ of the points, hence equals the unique decoding $\hat W$, whose evaluation
differs from the folding claim, which is again (C).

\emph{Challenges in state (C).} \Cref{lem:foldsound} below shows that each $\sigma_{i+1}$ leaves (C) with
probability at most $(w+2)/|\K|$, that the final message cannot leave (C), and that the query vector leaves
(C) with probability at most $(1-\delta)^Q$.

All errors are bounded by the entries of \cref{tab:rbr}. The bound of \cref{thm:rbr} is the maximum over
challenges, not a sum over phases: round-by-round soundness is a local property, and the compiler theorems
account for the adversary's number of oracle queries.

\section{The Folding Test}\label{sec:sup-fold}

\emph{Setting.} $D_0=\langle\omega\rangle$ has order $w=8c$, $c=2^\ell$, and $D_i=D_0^{2^i}$ has order $w/2^i$. Layer $i$ uses
the code $C_i=\RS[D_i,2c/2^i]$, of rate $1/4$ for every $i$; the last layer is $C_\ell=\RS[8,2]$. The first word
$\pi^{(0)}$ is the virtual word of $W$, fixed once $\theta$ is chosen, because it is a fixed combination of group
oracles whose roots precede every challenge of the opening. For $1\le i<\ell$ the prover commits to
$\pi^{(i)}:D_i\to\K$; after $\sigma_\ell$ it sends $(\eta_0,\eta_1)$, which defines $\pi^{(\ell)}(x)=\eta_0+\eta_1x$ on $D_\ell$, a
codeword of $C_\ell$. For a word $f$ on $D_{i-1}$, $\mathrm{Fold}_\sigma(f)(x^2)=\frac{f(x)+f(-x)}2+\sigma\frac{f(x)-f(-x)}{2x}$, hence
$\mathrm{Fold}_\sigma(f)=f_e+\sigma f_o$ is a line in $\sigma$, with $f$ a codeword of $C_{i-1}$ iff $f_e,f_o\in C_i$.

\emph{Queries.} A query is a uniform leaf $L\in[w/2]$, i.e.\ a pair $\{\pm x\}\subset D_0$, equivalently a uniform
$y=x^2\in D_1$; its chain is $y_1=y$, $y_{i+1}=y_i^2$, and $y_i$ is uniform in $D_i$. The check at layer $i$
($1\le i\le\ell$) is $\mathrm{Fold}_{\sigma_i}(\pi^{(i-1)})(y_i)=\pi^{(i)}(y_i)$; the verifier reads $\pi^{(i-1)}$ at both square roots of $y_i$
from the opened pair (for $i=1$, from the opened group columns). The $Q$ queries are independent.

\emph{Evaluation functional.} The message of $v\in C_i$ has $2c/2^i$ coefficients; its first half is the
partially evaluated data half and its second half the folded extension. The folding claim after round $i$ is
the claim of the sumcheck for $\sum_b\tilde W(b)\eq(\beta,b)$ after $i$ rounds, which depends only on the data half.
At the end, the verifier checks $g_\ell(\sigma_\ell)=\eta_0\,\eq(\beta,\sigma)$; $\eta_1$ is unconstrained.

\begin{lemma}[Round-by-round soundness of the folding test]\label{lem:foldsound}
Let $\Phi_i$, $v_i$ and state (C) be as in \cref{sec:sup-rbr}. (1) If state (C) holds after $\sigma_i$ ($i<\ell$), then for every
committed $\pi^{(i)}$ and every round message $g_{i+1}$ that passes the sumcheck check, state (C) holds after
$\sigma_{i+1}$ except with probability at most $(w/2^{i+1}+2)/|\K|$. (2) If (C) holds after $\sigma_\ell$, then for every final
message $(\eta_0,\eta_1)$ either the final sumcheck check fails or the fraction of query points that pass all checks is
below $1-\delta$. (3) In the latter case, the query vector passes with probability below $(1-\delta)^Q$.
\end{lemma}
\begin{proof}
(1) The committed word $\pi^{(i)}$ fixes $G_{i+1}=\{y\in G_i: F_i(y_i)=\pi^{(i)}(y_i)\}$ before $\sigma_{i+1}$ (for $i=0$ there
is no check at layer $0$, $\pi^{(0)}=F_0$ and $G_1=D_1$). Define the weight
$\mu(z)=\Pr_y[y\in G_{i+1}\mid y_{i+1}=z]$ on $D_{i+1}$. Then $\Phi_{i+1}$ is the $\mu$-weighted agreement of the line
$F_{i+1}=\pi^{(i)}_e+\sigma_{i+1}\pi^{(i)}_o$ with $C_{i+1}$. By the weighted correlated-agreement theorem for Reed--Solomon
codes in the unique-decoding regime~\cite{bciks20} (the version with weights used there for FRI), either the
set of $\sigma$ with $\mu$-weighted agreement at least $1-\delta$ has density at most $|D_{i+1}|/|\K|$, or there are $u_e,u_o\in C_{i+1}$
and $S\subseteq D_{i+1}$ of $\mu$-weight at least $1-\delta$ on which $\pi^{(i)}_e=u_e$ and $\pi^{(i)}_o=u_o$. In the second case
$u=u_e(X^2)+Xu_o(X^2)\in C_i$ agrees with $\pi^{(i)}$ at both points above every $z\in S$, and for $y\in G_{i+1}$ with
$y_{i+1}\in S$ we have $F_i(y_i)=\pi^{(i)}(y_i)=u(y_i)$; hence $\Pr_y[y\in G_i\wedge F_i(y_i)=u(y_i)]\ge1-\delta$, i.e.\ $\Phi_i\ge1-\delta$ with
$v_i=u$ by uniqueness. Hence, except with probability $|D_{i+1}|/|\K|$ over $\sigma_{i+1}$: if $\Phi_i<1-\delta$ then $\Phi_{i+1}<1-\delta$;
and if $\Phi_i\ge1-\delta$, then whenever $\Phi_{i+1}\ge1-\delta$ the maximizing codeword is $v_{i+1}=\mathrm{Fold}_{\sigma_{i+1}}(v_i)$, because
$F_{i+1}$ agrees with $\mathrm{Fold}_{\sigma_{i+1}}(u)$ on $S$ and the maximizer is unique. In the latter case the current claim
is false for $v_i$; if $g_{i+1}$ passes the check, it differs from the true round polynomial of $v_i$'s message (of
degree $2$), and the next claim is true for $v_{i+1}$ with probability at most $2/|\K|$.

(2) After $\sigma_\ell$, if $\Phi_\ell<1-\delta$, the fraction of $y\in G_\ell$ with $F_\ell(y_\ell)=\pi^{(\ell)}(y_\ell)$ is at most $\Phi_\ell<1-\delta$,
since $\pi^{(\ell)}\in C_\ell$. If $\Phi_\ell\ge1-\delta$ with $v_\ell$ inconsistent with the claim: if $\pi^{(\ell)}=v_\ell$, then
$\eta_0\,\eq(\beta,\sigma)$ is the true final value for $v_\ell$ and differs from the claim, and the final sumcheck check fails;
otherwise $\pi^{(\ell)}$ and $v_\ell$ are distinct codewords of $\RS[8,2]$, which agree on at most one of the eight
points, and the passing fraction is at most $\delta+1/8=1/2<1-\delta$.

(3) The $Q$ query points are independent and uniform in $D_1$; a point outside the passing set makes a check
fail, and all $Q$ points lie in a set of density below $1-\delta$ with probability below $(1-\delta)^Q$.
\end{proof}

\emph{Global bound.} Summing the per-round errors of (1) over $\ell$ rounds and adding (3) gives the acceptance
bound $\ell(w+2)/|\K|+(1-\delta)^Q$ used in \cref{thm:sound}. The construction is BaseFold~\cite{basefold24} with the
final message sent in the clear as a polynomial of degree below $2$ on a final domain of size $8$; no
additional folding challenge is fixed to zero. The round-by-round analysis follows the state-function
analyses of FRI in~\cite{bgktz23,bt24}.

\section{The Rounding Gadget}\label{sec:sup-gadget}

Fix an output entry and drop its indices. Let $N$ be the exact integer of \cref{sec:bucket} and $c$ the
committed output with canonical triple $(\sigma,M,Q)$, $Q=w_bg+r$, limb $X=\sigma M2^r$, $P=2^r$, $\tau=g+d\ge1$ and
$U=P\beta^\tau$. Put $V=\sigma N-(M-\frac12)U\in\mathbb{Z}$; correct rounding is equivalent to
\begin{gather}
0\le V\le U;\qquad V\ge U/4\ \text{if }M=128,\,Q\ge1;\notag\\
V\notin\{0,U\}\ \text{if }M\text{ is odd}.\label{eq:sVcond}
\end{gather}

\emph{Columns.} The encoding of $c$: the limb $X$, the bucket indicators $E_g$, $g<G_C$, and the attributes
$P$, $\mathsf{sg}=\sigma$, $\mathsf{ev}=[M\text{ even}]$, $\mathsf{bd}=[M=128]$, $\mathsf{sub}=[M<128]$, $\mathsf{rz}=[r=0]$.
The decomposition of $V$: a bit $\mathsf{tp}$, integers $a$, $b'$, a bit $\mathsf{lt}$, digits $b_t$ for
$t<T_b=d+G_C-2$, and a field element $\mathsf{inv}$, with intended value
$\hat V=\mathsf{tp}\,U+a\beta^\tau/4+b'\beta^{\tau-1}+\sum_{t<\tau-1}b_t\beta^t$. The carries: $n_c$ digits $c_{t,u}\in[\beta]$ for
$t<T_c-1$, $T_c=\max(T_D,d+G_C,d_b+G_b)$, representing $c_t=\sum_uc_{t,u}\beta^u-\beta^{n_c}/2$, and $c_{-1}=c_{T_c-1}=0$.

\emph{Lookups.} (L1) $(X,P,\mathsf{sg},\mathsf{ev},\mathsf{bd},\mathsf{sub},\mathsf{rz})$ is a row of the public table of
all such tuples with either $M\in[128,256)$ and $r<w_b$, or $M<128$ and $r=0$, with $\sigma=+1$ when $M=0$ ($3327$
rows for $w_b=12$; the rows are in bijection with their limbs). (L2) $(a,P,\mathsf{lt})\in\{(a,2^r,[a<2^r]):r<w_b,a<4\cdot2^r\}$.
(L3) $b'\in[\beta/4]$. (L4) $b_t\in[\beta]$ and $c_{t,u}\in[\beta]$.

\emph{Constraints} (with $E_g=0$ outside $[G_C]$, $b_t=0$ for $t\ge T_b$, $D^{(t)}=0$ for $t\ge T_D$, $S=a+b'+\sum_tb_t$):
(C1) $E_g(1-E_g)=0$ and $\sum_gE_g=1$;
(C2) $\mathsf{sub}\,(1-E_0)=0$;
(C3) $\mathsf{tp}(1-\mathsf{tp})=0$, $\mathsf{tp}\,a=\mathsf{tp}\,b'=\mathsf{tp}\,b_t=0$;
(C4) $b_t\sum_{g\le t-d+1}E_g=0$;
(C5) $\mathsf{bd}\,(1-E_0\,\mathsf{rz})(1-\mathsf{tp})\,\mathsf{lt}=0$;
(C6) $(1-\mathsf{ev})\,\mathsf{tp}=0$ and $(1-\mathsf{ev})(S\cdot\mathsf{inv}-1)=0$;
(C7) $e_t+c_{t-1}-\beta c_t=0$ for $t<T_c$, with
\begin{multline*}
e_t=2D^{(t)}+2X^bE^b_{t-d_b}-(2X-\mathsf{sg}\,P)E_{t-d}\\
-2\,\mathsf{sg}\bigl(\mathsf{tp}\,PE_{t-d}+(a\tfrac{\beta}4+b')E_{t-d+1}+b_t\bigr).
\end{multline*}

Let $\Xi=255\cdot2^{w_b-1}$ ($=522{,}240$ for $w_b=12$) bound the limbs, and let
\[
E_{\max}=2k\Xi^2+4\Xi+2\beta^2+4\beta ,
\]
which bounds $|e_t|$ for all column values allowed by the lookups and indicator constraints: $|2D^{(t)}|\le2k\Xi^2$,
$|2X^bE^b|\le2\Xi$, $|(2X-\mathsf{sg}P)E|\le2\Xi+\beta/2$, and $2(\mathsf{tp}P+a\beta/4+b'+b_t)<\beta+\beta^2+\beta/2+2\beta$, since
$P\le\beta/2$, $a<4P\le2\beta$, $b'<\beta/4$ and $b_t<\beta$.

\begin{lemma}\label{lem:sgadget}
Assume $E_{\max}+(\beta+1)\beta^{n_c}/2<p$, $E_{\max}/(\beta-1)<\beta^{n_c}/2$, $(T_b+3)\beta<p$ and $G_C<p$, and that the
$D^{(t)}$ hold the true limb products. (1) If (L1)--(L4) and (C1)--(C7) hold over $\Fp$, then $(X,E)$ is the
canonical encoding of $c$ and $c=\mathsf{RN}(N2^{e_A+e_B})$, with $|N2^{e_A+e_B}|$ below the overflow
threshold. (2) Conversely, if $c=\mathsf{RN}(N2^{e_A+e_B})$, an assignment satisfying all lookups and
constraints exists and is computable in $O(T_c)$ integer operations.
\end{lemma}
\begin{proof}
\emph{Encoding.} By (L1), $X=\sigma M2^r$ with the stated attributes, and either $M\ge128$, or $M<128$ and $r=0$; by
(C1) and $G_C<p$ exactly one $E_g$ is $1$; if $M<128$, (C2) forces $g=0$, hence $Q=0$. Therefore the triple is canonical
(zero only as $+0$, by (L1)) and $c=X\beta^\tau2^{e_A+e_B}$.

\emph{Range of $\hat V$.} By (L2)--(L4) and (C3), $\mathsf{tp}\in\{0,1\}$, $a<4P$, $\mathsf{lt}=[a<P]$, $b'<\beta/4$, $b_t<\beta$;
(C4) gives $b_t=0$ for $t\ge\tau-1$; $\mathsf{tp}=1$ forces $a=b'=b_t=0$. If $\mathsf{tp}=1$, $\hat V=U$. Otherwise
$0\le\hat V\le(4P-1)\beta^\tau/4+(\beta/4-1)\beta^{\tau-1}+\beta^{\tau-1}-1=U-1$, and $\hat V\ge U/4$ iff $a\ge P$; $\hat V=0$ iff $S=0$.
Since $\tau\ge1$ and $\beta=2^{12}$, $\beta^\tau/4$ and $U/4$ are integers.

\emph{Carries.} $c_t\in[-\beta^{n_c}/2,\beta^{n_c}/2)$ by (L4), $c_{-1}=c_{T_c-1}=0$, and $|e_t|\le E_{\max}$ as shown before the
lemma.
Hence $e_t+c_{t-1}-\beta c_t$ is an integer of absolute value below $E_{\max}+(\beta+1)\beta^{n_c}/2<p$ that is
divisible by $p$; hence it is zero. Summing $\beta^t$ times the $t$-th equation, the carries telescope to
$c_{T_c-1}\beta^{T_c}-c_{-1}=0$, hence $\sum_te_t\beta^t=0$. The indicators select $t=\tau$, $\tau-1$ and $g^b+d_b$, all in
$[T_c]$, hence $\sum_te_t\beta^t=2N-(2X-\sigma P)\beta^\tau-2\sigma\hat V$, and $(2X-\sigma P)\beta^\tau=2\sigma(M-\frac12)U$ gives
$\hat V=\sigma N-(M-\frac12)U=V$.

\emph{Rounding, by cases.} From the range of $\hat V$: $0\le V\le U$, i.e.\ $|v-c|\le u/2$. (i) $M=128$, $Q\ge1$
(normal binade boundary): $\mathsf{bd}=1$ and $E_0\mathsf{rz}=0$, and (C5) gives $\mathsf{tp}=1$ or $\mathsf{lt}=0$, hence
$V\ge U/4$, i.e.\ $v$ is not closer to the predecessor $c-u/2$. (ii) $M=128$, $Q=0$ (smallest normal value): $E_0\mathsf{rz}=1$
switches (C5) off; the predecessor is the subnormal $c-u$, and $V\ge0$ is the correct condition. (iii) $M$ odd:
$\mathsf{ev}=0$, (C6) gives $\mathsf{tp}=0$ and $S\cdot\mathsf{inv}=1$, hence $S\ne0$ as an integer ($S<(T_b+3)\beta<p$), hence
$V\notin\{0,U\}$: ties are excluded and go to the even neighbour. (iv) $M$ even, $M\ne128$, including zero
and subnormals ($M<128$, $Q=0$, spacing $u$ on both sides): $0\le V\le U$ is the rounding interval including
both ties, which belong to $c$. (v) The largest element has $M=255$, odd, hence $V<U$ and $|v|$ stays below the
overflow threshold. Cases (i)--(v) are the characterization of correct rounding to nearest, ties to even,
hence $c=\mathsf{RN}(v)$.

\emph{Completeness.} For $c=\mathsf{RN}(v)$ set the encoding from the canonical triple; $V$ satisfies
\eqref{eq:sVcond}. If $V=U$ set $\mathsf{tp}=1$ and the rest of the decomposition to $0$; otherwise $\mathsf{tp}=0$,
$a=\lfloor V/(\beta^\tau/4)\rfloor$, $b'$ the next quotient by $\beta^{\tau-1}$, and $b_t$ the base-$\beta$ digits of the
remainder. Set $\mathsf{inv}=S^{-1}$ for odd $M$ ($S\ge1$) and $0$ otherwise. Since $\sum_te_t\beta^t=0$, the integers
$c_t=\beta^{-(t+1)}\sum_{s\le t}e_s\beta^s$ satisfy (C7) with $c_{T_c-1}=0$, and $|c_t|<E_{\max}/(\beta-1)<\beta^{n_c}/2$, hence their
shifted digits exist.
\end{proof}

\begin{table}[t]
\centering\footnotesize\setlength{\tabcolsep}{2pt}
\caption{Boundary cases of the gadget for $w_b=12$ (in units of $2^{e_A+e_B}$, $U$ the spacing at $c$).}\label{tab:sgcases}
\begin{tabular}{@{}lll@{}}
\toprule
output $c$ & condition on $V$ & enforced by\\
\midrule
zero ($M=0$, $\sigma=+1$) & $0\le V\le U$ & L1, range of $\hat V$\\
subnormal, $M$ odd & $0<V<U$ & C6\\
smallest normal ($M=128$, $Q=0$) & $0\le V\le U$ & C5 off ($E_0\mathsf{rz}=1$)\\
binade boundary ($M=128$, $Q\ge1$) & $U/4\le V\le U$ & C5\\
largest value ($M=255$) & $0<V<U$ & C6 (no overflow)\\
\bottomrule
\end{tabular}
\end{table}

\emph{Parameter certificate.} For $w_b=12$, $n_c=4$ and $k\le8192$: $E_{\max}=4{,}468{,}484{,}010{,}418{,}176$ (at $k=8192$),
$E_{\max}+(\beta+1)\beta^4/2=581{,}069{,}973{,}802{,}196{,}992<p$, and $E_{\max}/(\beta-1)<1.092\cdot10^{12}<\beta^4/2=140{,}737{,}488{,}355{,}328$;
$G_C=4$ and $T_b\le d+G_C-2$ are small, hence $(T_b+3)\beta<p$. The plan constructor, which the prover and the
verifier both run on the public plan, checks the alignment conditions and both inequalities for every gadget
with its own inner dimension $k$, and rejects a plan that violates them.

\section{Oracle Simulation and Leaf Entropy}\label{sec:sup-zk}

\emph{Proof of \cref{lem:leaf}.} \emph{Step 1: entropy of a hidden block.} Consider a group with $R_g$ data
rows and six masking rows, and an unopened leaf, i.e.\ a pair of positions $\pm x$ of $D_0$ not among the
queried pairs. Write $\pi_r(X)=A_r(X)+X^c\mathcal E_r(X)$, where $A_r$ has the M\"obius coefficients of row $r$ and
$\mathcal E_r$, of degree less than $e$, its extension symbols, which are uniform and independent of the witness,
of the pads and of each other. Fix the witness, the pads, the masking parts $A_r$ of the masking rows and the
challenges. The verifier's view depends on the $\mathcal E_r$ only through (i) the opened column pairs, at most $2Q$
points per row, and (ii) $\mathrm{ext}_W=\sum_r\omega_r\mathrm{ext}_r$, from which every later message of the opening is
computed (the $\omega_r\in\K$ are public; their $\Fp$-span has dimension $k\le3$, and $k\ge1$ unless every $\omega_r$
vanishes). Let
$V$ be the evaluation map of polynomials of degree $<e$ at the $2Q+2\le e$ distinct points formed by the opened
positions and $\pm x$; it is onto. Conditioned on (ii), the vector $(\mathcal E_r)_r$ is uniform on an affine
subspace whose direction is $\{(F_r):\sum_r\omega_rF_r=0\}$, and its image under $V$ is uniform on the affine
subspace with direction $\{(v_r):\sum_r\omega_rv_r=0\}$: given such $(v_r)$, take preimages $F_r$; then
$G=\sum_r\omega_rF_r$ lies in $\mathrm{span}_{\Fp}(\omega_r)\otimes\ker V$, and $G$ is removed by correcting $k$ rows whose
coefficients form a basis of that span by elements of $\ker V$. Conditioning further on (i) fixes the coordinates at the opened points.
Hence the $2(R_g+6)$ values $\pi_r(\pm x)$ are uniform on an affine subspace of codimension at most $2k\le6$ ($k$
$\Fp$-relations at $x$ and $k$ at $-x$), and any $2m$ of them, in particular the $2\min(8,R_g+6)\ge14$ values of
the first block $B_1$, have min-entropy at least $(14-6)\log_2p=8\log_2p$. Merkle roots, authentication paths
and the digests of the leaf do not enter this conditioning: as shown in Step 2, on the event $G$ they are
independent of the block. For a pool leaf, a single column of the six pool rows ($48$ bytes), the same
argument with $250+1\le256$ points and the three relations of the revealed combination $U+\rho'd$ gives
$(6-3)\log_2p$.

\emph{Step 2: the two experiments agree on $G$.} Implement the oracle in both experiments by lazy sampling.
In the real experiment the prover queries, for every unopened group leaf, its blocks and its chain inputs,
and the leaf digest is the answer at the last chain input. Suppose $G$ holds: no hidden input is queried by
the distinguisher, every hidden input occurs once in the honest evaluations and differs from every other
input evaluated there, and distinct inputs have distinct outputs. Then the answer
$H(B_1)$ is used only in the first chain input; every chain input $h_{j-1}\|H(B_j)$ contains the unqueried answer
$h_{j-1}$ (or $H(B_1)$ for $j=1$), and by $G$ it is distinct from every inner-node input and from every input of
another leaf, and its answer is used only in the next chain input or as the leaf digest. By deferred
decision the leaf digest is therefore a uniform value independent of everything else in the view, which is
exactly how the simulator samples it; the inner nodes are then computed by the same oracle in both
experiments, and a later block $B_j$, $j\ge2$, can be queried freely, because its answer occurs only inside a
hidden chain input. Input lengths do not separate all kinds (chain and inner-node inputs, and a later block of four rows,
have $64$ bytes; pool leaves and a later block of three rows have $48$), and the fixed $h_0=0^{256}$ is
public; coincidences of these kinds are excluded by $G$ and bounded in Step 3. The same holds for pool leaves, whose digest is
the answer at the hidden leaf input. Hence the experiments are identical up to the first hidden query or
prover collision.

\emph{Step 3: the bad events.} \emph{Repetitions and collisions.} Consider two different occurrences in the
honest evaluations, at least one of them hidden. Every value of a row at a point is the sum of a fixed part
and the evaluation of its uniform extension polynomial, and since $e\ge2$ the evaluations of one row at two
distinct points are independent and uniform, as are those of different rows or groups. Two block or leaf
inputs that are equal as strings therefore agree in at least six independent uniform coordinates ($14$ for a
first block, $6$ for a pool leaf): probability at most $p^{-6}$. An input that contains an oracle output
(a chain or inner-node input, including those with $h_0$) equals another input only if that output, uniform
over $256$ bits, takes a value fixed by the other input: probability at most $2^{-256}$ per pair, which also
bounds equal outputs of distinct inputs. A union bound over at most $N_H^2/2$ pairs gives
$N_H^2(p^{-6}+2^{-256})$; this event does not depend on the distinguisher. In particular, the coincidence in which two
unopened pool columns are equal, which requires $\pi_r(a)=\pi_r(b)$ for all six rows, is included with probability at
most $p^{-6}$ per pair. \emph{The first hidden query.} Fix a query $j\le t$ and condition on the view up to query $j$ and on no hidden query among the earlier
ones. By Step 2 this view is independent of the hidden values beyond the conditioning of Step 1, and
the earlier misses exclude at most $t$ candidates for each hidden value. A block $B_1$ has min-entropy at least
$8\log_2p$, hence the query equals one of the $N_L$ blocks with probability at most $N_Lp^{-8}/(1-tp^{-8})$; a chain
input contains a uniform unqueried $256$-bit answer, which gives $N_C2^{-256}/(1-t2^{-256})$; a pool leaf gives
$N_Pp^{-3}/(1-tp^{-3})$. For $t\le2^{64}$ each denominator exceeds $1/2$, and a union bound over the $t$ queries gives
$\varepsilon_{\mathrm{RO}}$. \qed

\emph{A regression example for the pad condition.} A single hidden scalar $d\in\Fp$ with one pad entry $\pi$ is
revealed at $q\in\K\setminus\Fp$ as $f(q)=(1-q)d+q\pi=d+q(\pi-d)$; in the basis $(1,q,q^2)$ of $\K$ over $\Fp$ its first coordinate
is $d$. This is why \cref{lem:onto} asks for two free coordinates outside $\Fp$, and why condition $\mathsf H$
must be checked for every claim on a table of few entries or a Boolean-fixed slice. Every committed table of
our plan has at least $16$ entries.

\section{Lookups and the Mask Pool}\label{sec:sup-lookup}

\emph{Lookups.} For a phase with lookups $\ell$ into tables with tags $\iota_\ell$, the verifier checks, by masked
zero sums on the data halves, $h_\ell\cdot(\xi-\iota_\ell-\sum_k\gamma^ka_{\ell,k})=1$ for every lookup and
$h_T\cdot(\xi-t)=m$ for the concatenated compressed public table $t$, which it evaluates itself, and by one masked
sumcheck over $\{0,1\}\times\{0,1\}^{\nu_{\max}}$ the identity $\sum_{y,x}(1-y)\bigl[\sum_\ell\iota^{\mathrm{emb}}_\ell h_\ell(y,x)-h_T(y,x)\bigr]=0$, where
$\iota^{\mathrm{emb}}_\ell$ embeds the domain of lookup $\ell$ into the low variables. On the data half this states
$\sum_\ell\sum_x(\xi-f_\ell(x))^{-1}=\sum_jm_j(\xi-t_j)^{-1}$, the LogUp identity. Its soundness is transition (5) of
\cref{sec:sup-rbr}; the constraints have degree $2$ in the committed tables and degree at most $8$ in $\gamma$ once
the compression is expanded, which the batching challenges cover. The multiplicities are bounded by the
number of lookups, below $2^{28}<p$; hence no characteristic-$p$ cancellation occurs.

\emph{Mask pool.} With $n_{\mathrm{sc}}$ masked sumchecks in a phase using $S$ slots in total, the pool holds $8$
coefficients in $\K$ per slot; slots are assigned in the order in which the sumchecks run and are never
reused. Its dimensions are $c_{\mathrm{pool}}=\max(2,2^{\lceil\log_2 8S\rceil})$, i.e.\ $8192$ for the block phases
($S=977$, or $993$ with $c\le2^{17}$) and at most $2048$ for the others; six rows over $\Fp$ of length $c_{\mathrm{pool}}$,
namely the three $\Fp$-components $U_0,U_1,U_2$ of the coefficient vector $U\in\K^{c_{\mathrm{pool}}}$ and of a uniform pad
vector $d\in\K^{c_{\mathrm{pool}}}$; $e_{\mathrm{pool}}=256$ uniform extension symbols per row; and a Reed--Solomon code of
length $w_{\mathrm{pool}}=4c_{\mathrm{pool}}$ if $c_{\mathrm{pool}}\ge4096$ and $2^{\lceil\log_2 4(c_{\mathrm{pool}}+256)\rceil}$ otherwise; hence
$w_{\mathrm{pool}}\le2^{15}$ and the rate $(c_{\mathrm{pool}}+256)/w_{\mathrm{pool}}$ is at most $4352/16384<0.266$. A leaf is one column of
the six rows. The protocol is:
(1) after the phase's group commitments, the prover commits to the pool and the root is absorbed;
(2) every masked sumcheck announces $\Gamma$ and, at its end, $\gamma_j=G_j(r_j)$, where $G_j(r_j)=\langle U,\Omega_j\rangle$ for a
public vector $\Omega_j$ that holds the powers $1,r_{j,i},\dots,r_{j,i}^7$ of the $i$-th challenge at the $i$-th slot of
sumcheck $j$;
(3) after the last sumcheck the verifier sends $\lambda\in\K$; with $\Omega_\lambda=\sum_j\lambda^j\Omega_j$ the prover announces
$\tau=\langle d,\Omega_\lambda\rangle\in\K$;
(4) the verifier sends $\rho'\in\K\setminus\{0\}$, and the prover reveals the message of the row combination
$u=U+\rho'd=\sum_k w^k(U_k+\rho'd_k)$ including its extension;
(5) the verifier draws $250$ column positions, checks their authentication paths and that the encoding of
$u$ agrees at each with the same combination of the opened column, and accepts the evaluations if
$\langle u,\Omega_\lambda\rangle=\sum_j\lambda^j\gamma_j+\rho'\tau$.
If some $\gamma_j$ is false for the committed (decoded) $U$, the batched equation $\sum_j\lambda^j(\gamma_j-\langle\hat U,\Omega_j\rangle)\ne0$
except for at most $n_{\mathrm{sc}}-1$ values of $\lambda$. If the six rows are jointly close, the opened $u$ must equal
$\hat U+\rho'\hat d$, and $\langle\hat U,\Omega_\lambda\rangle+\rho'\langle\hat d,\Omega_\lambda\rangle-\sum_j\lambda^j\gamma_j-\rho'\tau$ is a non-zero linear polynomial in
$\rho'$, fixed before $\rho'$, with at most one root among $|\K|-1$ admissible values. If the rows are jointly far, by
the line theorem the combination is far except with probability $w_{\mathrm{pool}}/|\K|\le2^{15}/|\K|$, and the $250$ queries
miss its errors with probability at most $(1-\delta_{\mathrm{pool}})^{250}\le0.634^{250}<2^{-164.36}$, where $\delta_{\mathrm{pool}}=0.366$ is
below half the relative distance, which exceeds $1-0.266$. Altogether the pool errors are at most
$(n_{\mathrm{sc}}-1)/|\K|$, $1/(|\K|-1)$ and $0.634^{250}+2^{15}/|\K|<2^{-164}$, the last one being the row of
\cref{tab:rbr}. The announced sums $\Gamma$ need no separate check: they enter the sumcheck claim before $\rho$
(transition (3)).

\section{Efficiency Bounds}\label{sec:sup-eff}

A deduplicated Merkle multiproof for $q$ distinct leaves of a tree of height $h$ needs at most
$q(h-\lfloor\log_2q\rfloor+1)$ sibling hashes: the $q$ paths share the top $\lfloor\log_2q\rfloor$ levels, where at most $2^{j}\le q$
nodes per level are needed, and below them each path needs at most one sibling per level. For the last
committed folded layers, where $q$ is close to the number of leaves, the bound remains non-negative because
$q_i\le n_i=2^{h_i}$. The verifier's leaf hashing processes $\lceil(R_g+6)/8\rceil$ fixed-size chain blocks per opened leaf of
group $g$, which gives the term $Q\sum_g\lceil(R_g+6)/8\rceil$ of \cref{thm:eff}.

\section{Proofs of the Hiding Results}\label{sec:sup-hide}

\subsection{Proof of \cref{thm:hide}}
\begin{proof}
Condition on the tables, the claims, the challenges and the revealed $y_e$; the remaining randomness is
that of the masking rows and of the extension symbols. $M_g$ and $M'_g$ are uniform and independent in
$\K^c$ together with their extensions, and independent of the data. Hence $\mu_g=\tilde M_g(\beta)$ is uniform
(\cref{lem:onto}, last statement) and the $\mu_g$ are independent across groups. Conditioned on all rows
other than the $M'_g$, $X=\sum_g\zeta'_gM'_g$ is uniform in $\K^c$ unless every $\zeta'_g$ vanishes; hence $z=\tilde Z(\beta)$,
which equals a value fixed by the other rows plus $\tilde X(\beta)$, is uniform and independent of $(\mu_g)_g$.
This is the joint distribution of $((\mu_g)_g,z)$ \emph{before} conditioning on $y_W$; the verifier's value
$y_W=y+\sum_g\lambda'^{\,g+1}\mu_g+\theta z$ is a deterministic function of it and of $y$; hence, conditioned on $y_W$ the
pair is uniform on the hyperplane $\sum_g\lambda'^{\,g+1}\mu_g+\theta z=y_W-y$, not on $\K^{n_g+1}$. The simulator
therefore samples $(\mu_g)_g$ and $z$ uniformly and computes $y_W$; it needs $y$, which it has received.

Given $(\mu_g)_g$ and $z$, write the masking part of $W$ as
$\sum_g\lambda'^{\,g+1}M_g+\theta(\sum_{g,k<3}\zeta_{g,k}M_{g,k}+X)$. Conditioned on the $M_g$, on the first three masking
rows and on $z$, the vector $X$ is uniform on the affine set $\{\tilde X(\beta)=\text{fixed}\}$, and $\theta X$ with
$\theta\ne0$ is uniform on a translate of the hyperplane $\{v:\tilde v(\beta)=0\}$. Hence $\Mob(W)$ is uniform on
the fiber $\{\tilde W(\beta)=y_W\}$, whatever the data. The extension part $\mathrm{ext}_W$ has the masking
contribution $\theta\sum_g\zeta'_g\mathrm{ext}(M'_g)$, which is uniform and independent of everything above. The folding
messages, folded codewords and $(\eta_0,\eta_1)$ are computed from $m_W$ and the challenges. For the columns:
given $m_W$, the extension symbols of every row are uniform on an affine subspace that contains every
extension vector orthogonal to the revealed combination; the codeword of an extension vector at the at
most $2Q<e$ distinct opened positions is the image of a diagonal matrix times a Vandermonde matrix of full
rank, hence the opened values are uniform subject to the relations with $m_W$.
\end{proof}

\subsection{Proof of \cref{lem:onto}}
\begin{proof}
The span of $\{\eq(\beta,x)\}_x$ equals the span of the monomials $\prod_{j\in S}\beta_j$, $S\subseteq[\ell]$,
since the two families are related by an invertible integer matrix (the M\"obius transform). It
contains $1$, $\beta_1$ and $\beta_2$; these span $\K$ unless $\beta_1\in\Fp$ (probability $1/p^2$) or $\beta_2$ lies in
the two-dimensional $\Fp$-span of $1$ and $\beta_1$ (probability $1/p$). For $\ell\le1$ the span has dimension at
most two. For a uniform $v\in\K^c$, $\sum_x v_x\eq(\beta,x)$ is uniform because the weights sum to one.
\end{proof}

\subsection{Proof of \cref{thm:zk}}
\begin{proof}
The simulator receives $(\mathcal P,\tau,y)$, samples the verifier coins and proceeds in four steps. (i) It
samples the vector of revealed evaluations uniformly; by $\mathsf H$ this changes the joint distribution
with the coins by at most $\varepsilon_{\mathsf H}$. (ii) For every masked sumcheck it samples the round messages
given its claimed sum and its final value, which are now fixed, and the announced mask values; since
every mask slot is used once and $\rho\ne0$, the real messages have exactly this
distribution~\cite{cfs17,libra19}. The pool opening reveals $U+\rho'd$ with a uniform pad table $d$ and is
uniform subject to the checked relation. (iii) For every opening it takes $y=\sum_e\kappa'^{\,e}y_e$ from the values sampled in (i),
samples $(\mu_g)_g$ and $z$ independently and uniformly, sets $y_W=y+\sum_g\lambda'^{\,g+1}\mu_g+\theta z$, samples the full
message $m_W$ uniformly on the fiber $\{\tilde W(\beta)=y_W\}$ (\cref{thm:hide}), computes the folding messages, folded codewords and final message from
$m_W$, and samples the opened columns uniformly subject to the relations with $m_W$; this is exact unless all
$\zeta'_g$ of a phase vanish. (iv) It samples the hash values of unopened leaves uniformly, computes the
Merkle trees from them, and answers other oracle queries by lazy sampling; by \cref{lem:leaf} this
differs from the real oracle with probability at most $\varepsilon_{\mathrm{RO}}$. A hybrid argument gives the bound.
\end{proof}

\end{document}